\documentclass[12pt]{article}
\usepackage{multirow}
\usepackage{booktabs}
\usepackage{dsfont}
\usepackage{subcaption}
\usepackage{amssymb}
\usepackage{amsmath}
\usepackage{amstext}
\usepackage{amsthm}
\usepackage{graphics} 
\usepackage{color,verbatim}
\usepackage{mathtools}
\usepackage{enumitem}
\usepackage{algorithm}
\usepackage{algpseudocode}
\usepackage{chngcntr}
\usepackage{xr}
\usepackage[bookmarks=false,
colorlinks,
linkcolor=blue,
anchorcolor=blue,
citecolor=blue,
filecolor=blue,
urlcolor=black
]{hyperref}
 
\DeclareMathOperator{\argmin}{argmin}

\def\squarebox#1{\hbox to #1{\hfill\vbox to #1{\vfill}}}
\def\boxit#1{\vbox{\hrule\hbox{\vrule\kern6pt
			\vbox{\kern6pt#1\kern6pt}\kern6pt\vrule}\hrule}}

\def\boxit#1{\vbox{\hrule\hbox{\vrule\kern6pt
          \vbox{\kern6pt#1\kern6pt}\kern6pt\vrule}\hrule}}

\def\sumk0p{\sum_{k=0}^\ell}

\renewcommand{\hat}{\widehat}

\graphicspath{{./Figures/}}

\numberwithin{equation}{section}
\allowdisplaybreaks

\newtheoremstyle{break}
  {9pt}
  {12pt}
  {\upshape}
  {}
  {\bfseries}
  {.}
  {
\newline}
  {}

\newtheorem{rem}{Remark}
\newtheorem{theo}{Theorem} 
\newtheorem{prop}{Proposition}

\newtheorem{defi}{Definition}
 
\newtheorem{ass}{Assumptions}
\theoremstyle{definition}

\theoremstyle{break}

\theoremstyle{remark} 

\usepackage{natbib}
\title{•}
\author{}
\date{}
\begin{document}
\begin{center}
{\bf \Large 
Dynamic Manifold Learning} \\[1cm]
\end{center}

\linespread{1}\selectfont
\begin{center}
Ruoxu Tan\footnote{Co-first author} \\
School of Mathematical Sciences and School of Economics and Management, Tongji University,
ruoxut@tongji.edu.cn\\ 
Huaqing Jin\footnotemark[1] \\
Department of Statistics and Data Science, Tsinghua University, huaqingjin@mail.tsinghua.edu.cn\\
Yiming Zang \\
Department of Sciences,  
North China University of Technology,
yiming.zang@ncut.edu.cn\\
Zhenhua Lin\footnote{Corresponding author} \\
Department of Statistics and Data Science, National University of Singapore,
linz@nus.edu.sg\\
\end{center}
\begin{abstract}
In many applications, signals from numerous locations or channels are observed across time, frequency, or another domain, yet existing dimension reduction methods largely rely on linear structure. We introduce a novel dynamic manifold framework in which the unknown low-dimensional geometry underlying these observations varies smoothly over the functional domain. Our method combines integrated graph Laplacian energy with a fractional Sobolev smoothness penalty to obtain nonlinear functional representations. The resulting continuum operator is self-adjoint, positive semidefinite, and has a discrete spectrum. We also develop a normalized formulation and a Nystr\"{o}m-type out-of-sample extrapolation method, while basis expansions reduce estimation to matrix eigenvalue problems. We establish convergence rates in probability for empirical operator evaluations, eigenvalues, and eigenspaces, together with a matching rate for out-of-sample extrapolation. Simulations show that the method improves clustering over existing functional and manifold learning methods while remaining competitive in classification. Applied to magnetoencephalography data, the proposed method achieves the best clustering of individuals with Alzheimer's disease and cognitively normal controls among the methods considered, and reveals interpretable differences across frequency bands and brain regions.

\end{abstract}


\linespread{1.7}\selectfont
\section{Introduction}\label{sc_intro}
High-dimensional  data that are dynamically collected arise naturally in neuroscience, where signals are measured across many spatial locations, channels, or brain regions and vary over a functional domain. For example, in task-based functional magnetic resonance imaging (fMRI), measurements are often aligned to a common experimental event, such as stimulus onset, and recorded over a window around that event. At each point in the window, measurements across a subject's brain locations form a high-dimensional vector, tracing a trajectory over time \citep{huang2024connectivity}. In some applications, the functional domain need not be time. In resting-state electroencephalography (EEG) and magnetoencephalography (MEG), for instance, spectral analysis yields channel- or region-specific power spectral density (PSD) curves with frequency as the functional domain \citep{hornero2008spectral}.

For simplicity, we refer to the functional-domain variable as ``time'' below, even when it represents frequency or another domain. At each point in the domain, measurements are typically collected at many sites and may be nonlinearly related through spatial connections. A low-dimensional manifold is therefore a plausible model for variation across subjects at each point. Because these relationships may change over time or frequency, a smoothly varying manifold can be more appropriate than a single fixed geometry. Low-dimensional representations that evolve over the functional domain can then reveal useful features for downstream analysis.

However, existing work on dynamic high-dimensional data or high-dimensional functional data has largely relied on linear methods. \citet{Hu2024} and \citet{Shao2025}, for example, developed dynamic principal component analysis methods that allow the principal eigenvalues and eigenvectors to vary over time. \citet{Guo2025} studied convergence rates for the mean and covariance functions in high-dimensional functional data. In supervised settings, \citet{Xue2024} developed a linear discriminant analysis method that is asymptotically optimal in classification risk, while \citet{Ouyang2025} incorporated outcome information into dynamic principal component analysis.

These linear approaches may be less effective when high-dimensional functional data lie on a nonlinear low-dimensional manifold. We therefore develop nonlinear dimension reduction techniques tailored to this setting. We formalize the notion of a dynamic manifold as a collection of static manifolds that vary smoothly over the functional domain, and postulate the corresponding manifold hypothesis: at each point in the domain, the high-dimensional data lie on an \emph{unknown} static Riemannian manifold. This hypothesis captures the nonlinear structure of the data and how it changes across the domain. It contrasts with related manifold hypotheses in functional data analysis: (1) multivariate functional data lie on a \textit{known}, static Riemannian manifold \citep{Dai2018,Lin2019,Dai2021,Shao2022}; and (2) \textit{one-dimensional} functional data have an unknown intrinsic Riemannian manifold structure \citep{Chen2012,Lin2021,Tan2024,Tan2026,Tan2026a}.

Based on our hypothesis, a natural starting point is to minimize the integrated graph Laplacian energy, following the general intuition of Laplacian eigenmaps \citep{Belkin2003}. However, in a functional space, this direct criterion yields only trivial solutions because the space is infinite-dimensional. We therefore develop a new dimension reduction method based on a smoothness penalty related to the fractional Sobolev space. The resulting operator is theoretically well-behaved, while commonly used penalties based on second derivatives or bounded kernels can lead to difficulties. Computationally, representing the low-dimensional coordinates through basis expansions reduces computation to matrix eigenvalue problems. For a future observation, we also develop an extension of the Nystr\"{o}m approach \citep{Fowlkes2004} suited to our setting. Our theory establishes fundamental properties of the associated operators and convergence rates. We summarize these methodological and theoretical contributions below.
\begin{itemize}
    \item We combine a fractional Sobolev smoothness penalty with the integrated graph Laplacian energy to reduce the dimension of high-dimensional functional data. We also adapt normalized Laplacian eigenmaps as a potentially more robust alternative and develop a fast, robust method to extrapolate future observations without recomputing the full procedure.

    \item We define the continuum penalized dynamic Laplace-Beltrami operator induced by our method and show that it is self-adjoint, positive semi-definite, and has the same discrete eigenvalues as the classical Laplace-Beltrami operator. Its time-varying structure requires new theoretical arguments. We also establish convergence of the empirical operator to its continuum counterpart, with rates for pointwise evaluation, eigenvalues, and eigenfunctions, and show that the out-of-sample extrapolation error achieves the same rate.
\end{itemize}

The resulting low-dimensional representations can support downstream tasks such as visualization, clustering, and classification. As a nonlinear dimension reduction method, our approach differs substantially from multivariate functional principal component analysis \citep{Happ2018}. Its dynamic structure also distinguishes it from manifold learning methods for high-dimensional vectors, including standard Laplacian eigenmaps \citep{Belkin2003} and UMAP \citep{McInnes2018}. In simulations, our approach outperforms these alternatives on downstream tasks, particularly clustering. We also apply it to resting-state MEG data from individuals with Alzheimer’s diseases (AD) and cognitively normal controls, where it achieves the best clustering performance among the methods considered. Further analysis reveals interpretable frequency-dependent group differences, especially in the delta and theta bands, and regional patterns involving the temporal, frontal, and parietal cortices.

The remainder of the article is organized as follows. Section~\ref{sc_mm} introduces the dynamic manifold and our proposed approach, and Section~\ref{sc_com} presents the within-sample and out-of-sample computational procedures. Section~\ref{sc_theory} develops the theoretical results. Sections~\ref{sc_sim} and \ref{sc_real} present the simulation studies and a real-data application, respectively. Section~\ref{sc_dis} concludes with a discussion.

\section{Model and Methodology}\label{sc_mm}

\subsection{Dynamic Manifold}

Let $\mathbf{X}=(X_{1},\ldots, X_{D})^\top$ be a $D$-dimensional functional observation on a compact domain which we scale to $[0,1]$ without loss of generality. Each component $X_j=X_j(\cdot)$, $j=1,\ldots,D$, is a square-integrable random process, that is, $X_j\in\mathbb{L}^2([0,1])$ with norm $\|X_j\|_{\mathbb{L}^2([0,1])}^2=\langle X_j,X_j\rangle_{\mathbb{L}^2([0,1])}=\int_0^1 X_j^2(t)\,dt<\infty$ almost surely. Accordingly, we write $\mathbf{X}\in\mathbb{L}^2([0,1];\mathbb{R}^D)$ when $\|\mathbf{X}\|_{\mathbb{L}^2([0,1];\mathbb{R}^D)}^2=\langle\mathbf{X},\mathbf{X}\rangle_{\mathbb{L}^2([0,1];\mathbb{R}^D)}=\sum_{j=1}^D\|X_j\|_{\mathbb{L}^2([0,1])}^2<\infty$ almost surely.

To capture the potentially nonlinear low-dimensional structure of $\mathbf{X}$, we assume that $\mathbf{X}(t)$ lies on a smooth manifold $\mathbb{M}(t)$ for each $t\in[0,1]$. We define the dynamic manifold $\mathbb{M}$ as the collection of these static manifolds, $\mathbb{M}=\cup_{t\in[0,1]}(\mathbb{M}(t),t)$. Although $\mathbb{M}(t)$ may vary with $t$, we require this variation to be smooth, so that information from nearby points can help characterize the manifold at $t$. Smoothness over the functional domain is also central to functional data analysis \citep{Wang2016,Hu2024,Guo2025}. Motivated by smoothness both within each $\mathbb{M}(t)$ and across $t\in[0,1]$, we formalize the definition of a dynamic manifold as follows.

\begin{defi}[dynamic manifold]\label{defi_dm}
A dynamic manifold $\mathbb{M}$ is a smooth $d+1$-dimensional manifold with boundary associated with a smooth submersion $\pi:\mathbb{M}\to[0,1]$ such that $\partial\mathbb{M}=\pi^{(-1)}(0)\cup \pi^{(-1)}(1)$, where $\pi^{(-1)}(t)=\{x\in\mathbb{M}:\pi(x) = t\}$. 
\end{defi} 
The smoothness in Definition~\ref{defi_dm} can be made precise by requiring $p$-times continuous differentiability. The projection map $\pi$ assigns each point of $\mathbb{M}$ to its corresponding domain value $t$, and its level set $\pi^{-1}(t)$ is the manifold $\mathbb{M}(t)$. Since $\pi$ is a submersion, every $t\in[0,1]$ is a regular value. Applying the regular value theorem with the boundary points treated separately, we obtain the following result.
\begin{prop}\label{prop_DM}
For a dynamic manifold $\mathbb{M}$ of dimension $d+1$, the set $\mathbb{M}(t) = \pi^{(-1)}(t)$ is a smooth $d$-dimensional manifold, for all $t\in[0,1]$.
\end{prop}

\begin{figure}
\centering
\includegraphics[width=0.6\linewidth]{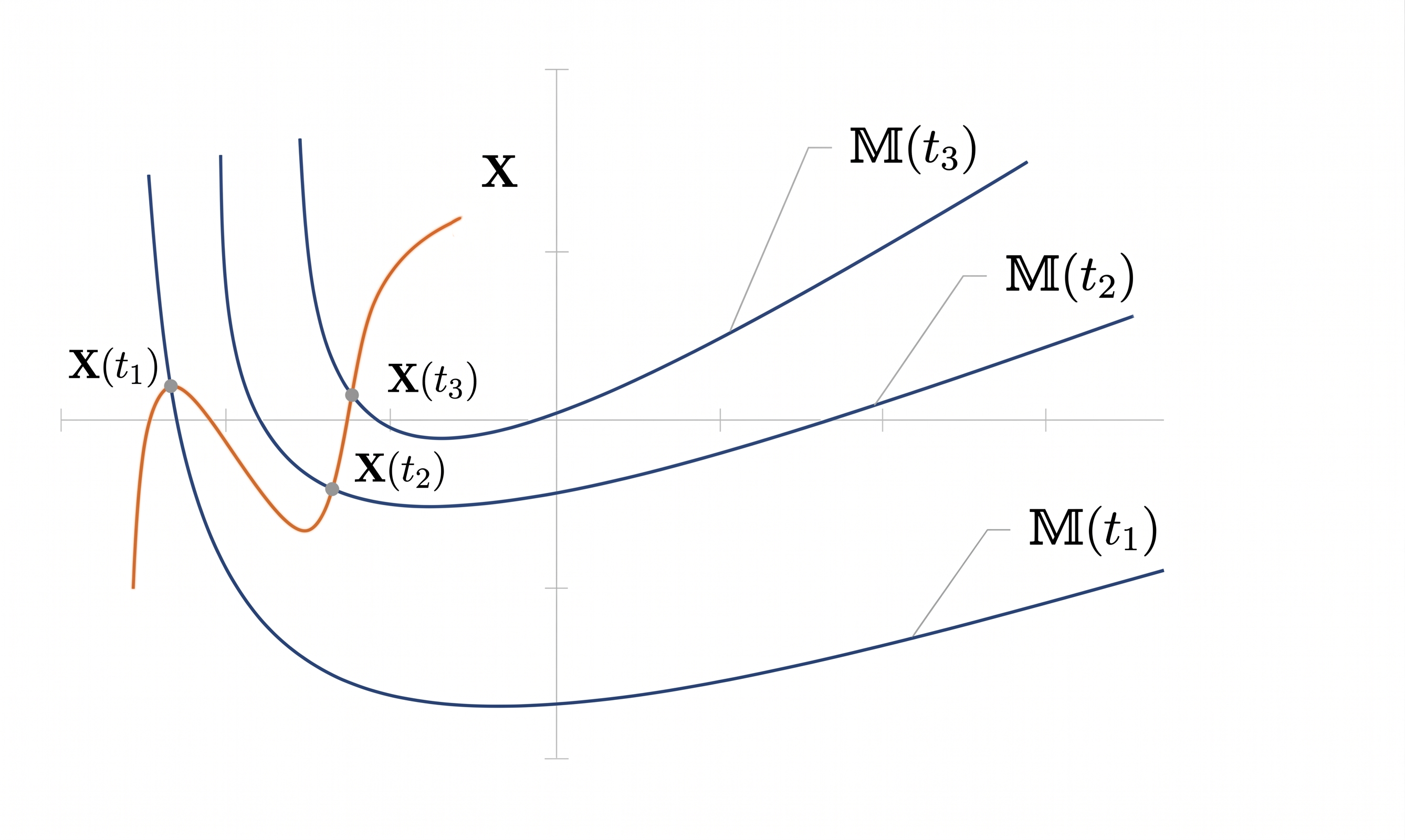}
\caption{Graphic illustration of a trajectory $\mathbf{X}$ passing through a 2-dimensional $\mathbb{M}$ at three time points. For all $t\in[0,1]$, $\mathbb{M}(t)$ is a 1-dimensional manifold (curve) embedded in $\mathbb{R}^2$.}\label{fg_DM_illu}
\end{figure} 

If $\mathbb{M}(t)$ is a Riemannian manifold for every $t\in[0,1]$, we call $\mathbb{M}$ a dynamic Riemannian manifold. We now postulate the manifold hypothesis: $\mathbf{X}$ lies on an \emph{unknown} dynamic Riemannian manifold $\mathbb{M}$. Specifically, for each $t\in[0,1]$, $\mathbf{X}(t)$ takes values in the unknown $d$-dimensional Riemannian manifold $\mathbb{M}(t)$, whose metric is induced by the ambient space $\mathbb{R}^D$. Also, $\mathbf{X}$ can be viewed as a trajectory in $\mathbb{M}$; see Figure~\ref{fg_DM_illu}. This hypothesis differs from those that assume a known manifold for multivariate functional data or an unknown manifold for one-dimensional functional data, as discussed in Section~\ref{sc_intro}.

Estimating an unknown manifold from a finite sample is challenging in manifold learning \citep{Yao2024}, and allowing it to vary with $t$ makes the task more intricate. Therefore, rather than estimating $\mathbb{M}$ directly, we seek low-dimensional representations that preserve its structure according to a chosen criterion \citep{Tenenbaum2000,Belkin2003}. A key distinction from existing manifold learning methods is that our low-dimensional representations are themselves random functions.

\subsection{Methodology}\label{sc_method}
Let $\{\mathbf{X}_i\}_{i=1}^n$ be an independent and identically distributed sample from the distribution of $\mathbf{X}$. Our goal is to obtain corresponding $d$-dimensional functional vectors $\{\mathbf{Z}_i=(Z_{i1},\ldots,Z_{id})^\top\}_{i=1}^n$ that serve as dimension-reduced representations of the observations $\{\mathbf{X}_i\}_{i=1}^n$.

If $\mathbf{X}_i$ were $D$-dimensional vectors, classical Laplacian eigenmaps (LE) \citep{Belkin2003} find low-dimensional representations $\mathbf{Z}_i\in \mathbb{R}^d$ by minimizing
\begin{align*}
\sum_{i,j=1}^n w_{ij} \|\mathbf{Z}_i-\mathbf{Z}_j\|_{\mathbb{R}^d}^2\,,
\end{align*}
where $w_{ij}$ weights the adjacency between $\mathbf{X}_i$ and $\mathbf{X}_j$. We adapt this construction to high-dimensional functional observations $\mathbf{X}_i$ by defining an adjacency graph $\mathbf{G}_t$ at each $t\in[0,1]$. Specifically, $\mathbf{G}_t$ is an $n\times n$ matrix with entry $\mathbf{G}_t(i,j)=1$ if $\mathbf{X}_i(t)$ and $\mathbf{X}_j(t)$ are adjacent, and $0$ otherwise. To promote both sparsity and connectivity, we set $\mathbf{G}_t=\mathbf{G}_{k\mathrm{NN},t}\cup \mathbf{G}_{\mathrm{MST},t}$, where, using Euclidean distance in $\mathbb{R}^D$, $\mathbf{G}_{k\mathrm{NN},t}$ denotes the symmetrized $k$-nearest-neighbor (k-NN) graph, in which $i$ and $j$ are connected if either is among the other's $k$ nearest neighbors, and $\mathbf{G}_{\mathrm{MST},t}$ denotes the minimum spanning tree (MST) at $t$. Let $W:\mathbb{R}^D\times\mathbb{R}^D\to[0,\infty)$ be a symmetric weight function, such as $W(x_1,x_2)=\exp(-\|x_1-x_2\|_{\mathbb{R}^D}^2/\sigma_b)$, where $\sigma_b>0$ is a tuning parameter. Define the $n\times n$ weight matrix $\mathbf{W}_t$ by setting $\mathbf{W}_t(i,j)=W(\mathbf{X}_i(t),\mathbf{X}_j(t))$ when $\mathbf{G}_t(i,j)=1$, and $0$ otherwise. We then define the between-individual cost as
\begin{align}\label{def_C_b}
\mathcal{C}_{\textrm{between}}^n = \sum_{i,j=1}^n\int_0^1  \mathbf{W}_t(i,j)\|\mathbf{Z}_i(t)-\mathbf{Z}_j(t)\|_{\mathbb{R}^d}^2\,dt  \,. 
\end{align}  

One might try to obtain the $\mathbf{Z}_i$'s by minimizing~\eqref{def_C_b}, but this criterion alone yields only trivial solutions. In classical LE, the constant solution $Z_{ij}\equiv c$ for all $i$ and $j$ is removed by discarding the first eigenvector of the graph Laplacian, and orthogonality ensures that the remaining eigenvectors are not constant. In a functional space, however, the problem is more severe: $\mathbb{L}^2([0,1])$ contains infinitely many mutually orthogonal functions. Thus, for any $d$, we can choose any orthogonal functions $g_1,\ldots,g_d\in\mathbb{L}^2([0,1])$ and set $Z_{ij}=g_j$ for every $i=1,\ldots,n$ and $j=1,\ldots,d$. This makes $\mathcal{C}_{\textrm{between}}^n=0$, and therefore minimizing~\eqref{def_C_b} alone cannot yield a meaningful solution.

To address this issue, we add a penalty that promotes smoothness of the low-dimensional representations $\mathbf{Z}_i$. One option, commonly used in spline fitting, is to penalize the norm of their second derivatives \citep{DeBoor1978}. However, ensuring positivity of the associated continuum operator with this penalty requires boundary conditions that may be difficult to specify in practice. Another option is to penalize $K(s,t)\|\mathbf{Z}_i(s)-\mathbf{Z}_i(t)\|_{\mathbb{R}^d}^2$ and integrate over $[0,1]\times[0,1]$, where $K$ is bounded and decreases with $|t-s|$. Yet, boundedness of this penalty alone does not ensure that the associated continuum operator has discrete eigenvalues.

Motivated by the need for an operator with suitable spectral properties, we introduce the novel within-individual cost
\begin{align}\label{def_C_w}
\mathcal{C}_{\textrm{within}}^n = \sum_{i=1}^n \int_0^1\int_0^1 \frac{\|\mathbf{Z}_i(s)-\mathbf{Z}_i(t)\|_{\mathbb{R}^d}^2}{|t-s|^{1+\alpha}}\,ds \,dt \,,   
\end{align} 
where $\alpha\in(0,1)$ is a tuning parameter. We exclude $\alpha=0$ and $\alpha=1$ to simplify the theory, although both values can be used in computation. The cost favors smoother representations $\mathbf{Z}_i$ by penalizing large differences $\|\mathbf{Z}_i(s)-\mathbf{Z}_i(t)\|_{\mathbb{R}^d}$ over small $|t-s|$. If $\mathcal{C}_{\textrm{within}}^n$ is finite, each $\mathbf{Z}_i$ belongs to the fractional Sobolev space
$$H^{\alpha/2,2}([0,1];\mathbb{R}^d)=\Big\{\mathbf{Z}\in \mathbb{L}^2([0,1];\mathbb{R}^d)\mid\int_0^1\int_0^1 \frac{\|\mathbf{Z}(s)-\mathbf{Z}(t)\|_{\mathbb{R}^d}^2}{|t-s|^{1+\alpha}}\,ds \,dt<\infty\Big\}\,.$$
The within-individual cost $\mathcal{C}_{\textrm{within}}^n$, together with the between-individual cost $\mathcal{C}_{\textrm{between}}^n$, induces associated operators that are well-behaved in theory. In particular, we will show in Theorem~\ref{theo_PSD} that the continuum operator based on a weighted sum of $\mathcal{C}_{\textrm{between}}^n$ and $\mathcal{C}_{\textrm{within}}^n$ is self-adjoint, positive semi-definite and admits discrete eigenvalues, which are shared by the classical Laplace-Beltrami operator for high-dimensional vectors \citep{Belkin2008,Calder2022}. 

We combine the between- and within-individual costs to obtain the low-dimensional representations through the following constrained minimization problem,
\begin{align}\label{def_whole_cost}
\min_{\mathbf{Z}_1,\ldots,\mathbf{Z}_n}\mathcal{C}_{\textrm{total}}^n = \min_{\mathbf{Z}_1,\ldots,\mathbf{Z}_n}(\mathcal{C}_{\textrm{between}}^n +2\lambda_{\rm prac}\mathcal{C}_{\textrm{within}}^n) \,,
\end{align}
subject to the normalization $n^{-1}\sum_{i=1}^n\int_0^1 Z_{ij}(t)Z_{i\ell}(t)\,dt=\mathds{1}\{j=\ell\}$ for $j,\ell=1,\ldots,d$, and orthogonality to constant functions, $n^{-1}\sum_{i=1}^n\int_0^1 Z_{ij}(t)\,dt=0$ for $j=1,\ldots,d$. The tuning parameter $\lambda_{\rm prac}>0$ balances the two costs and is related in order to the theoretical parameter $\lambda>0$ (see~\eqref{eq_lambda_order}). With an appropriate choice of $\lambda_{\rm prac}$, the solutions to~\eqref{def_whole_cost} give the desired low-dimensional representations. The orthogonality constraint excludes the common-constant solution, which the within-individual cost does not penalize. Representing $\mathbf{Z}$ through a basis expansion reduces the problem to a matrix eigenvalue problem, as detailed in Section~\ref{sc_com}.

\section{Estimation}\label{sc_com}  

\subsection{Within-sample Estimation}\label{sc_com_within} 

In practice, $\mathbf{X}_i$ may be observed only at discrete points and with measurement error. Presmoothing is a standard way to prepare such observations for analysis \citep{Ramsay2005}. As described in Section~\ref{sc_method}, our method uses the pointwise pairwise distances $\|\mathbf{X}_i(t)-\mathbf{X}_j(t)\|_{\mathbb{R}^D}$. If presmoothing or another technique estimates these distances consistently at a sufficiently fast rate, using the estimates instead of the true distances has an asymptotically negligible effect on our procedure. In what follows, we assume that accurate estimates of the pointwise pairwise distances are available.

We represent each $Z_{ij}$ using $m$ basis functions $\{\phi_\ell\}_{\ell=1}^m\subset\mathbb{L}^2([0,1])$,
\begin{align}\label{eq_basis}
    Z_{ij}(t) = \sum_{\ell=1}^m \xi_{ij\ell} \phi_\ell(t)=\boldsymbol{\xi}_{ij}^\top \boldsymbol{\phi}_t,\qquad~\textrm{for}~ t\in[0,1]\,,
\end{align}
where $\boldsymbol{\xi}_{ij}=(\xi_{ij1},\ldots,\xi_{ijm})^\top$ and $\boldsymbol{\phi}_t=(\phi_1(t),\ldots,\phi_m(t))^\top$. We choose a prespecified orthonormal set, such as Fourier functions or orthonormalized $B$-splines, and require that its span contains the constant function and is a subspace of $H^{\alpha/2,2}([0,1];\mathbb{R})$. This basis representation allows us to express the method of Section~\ref{sc_method} in matrix form.

For each $t\in[0,1]$, let $\mathbf{D}_t$ be the $n\times n$ diagonal degree matrix with entries $\mathbf{D}_t(i,i)=\sum_{j=1}^n\mathbf{W}_t(i,j)$, and let $\mathbf{L}_t=\mathbf{D}_t-\mathbf{W}_t$ be the corresponding graph Laplacian. The between-individual cost can then be written as
\begin{align*}
\mathcal{C}_{\textrm{between}}^n & =2\sum_{j=1}^d   \int_0^1 (\boldsymbol{\xi}_{1j}^\top \boldsymbol{\phi}_t,\ldots,\boldsymbol{\xi}_{nj}^\top \boldsymbol{\phi}_t)\mathbf{L}_t (\boldsymbol{\xi}_{1j}^\top \boldsymbol{\phi}_t,\ldots,\boldsymbol{\xi}_{nj}^\top \boldsymbol{\phi}_t)^\top\,dt= 2\sum_{j=1}^d   \boldsymbol{\Xi}_{j}^\top\mathbf{M}_{\rm{between}}\boldsymbol{\Xi}_{j}\,,
\end{align*}
where $\boldsymbol{\Xi}_{j} = (\boldsymbol{\xi}_{1j}^{\top}, \ldots, \boldsymbol{\xi}_{nj}^{\top})^{\top}$ and
$\mathbf{M}_{\rm{between}}=\int_0^1(\mathbf{I}_n \otimes \boldsymbol{\phi}_t)\mathbf{L}_t (\mathbf{I}_n \otimes \boldsymbol{\phi}_t^\top)\,dt $. Here, $\otimes$ denotes the Kronecker product, and $\mathbf{I}_n$ is the $n\times n$ identity matrix. The within-individual cost has a similar quadratic form
\begin{align*}
\mathcal{C}_{\textrm{within}}^n  & = \sum_{j=1}^d \sum_{i=1}^n \int_0^1 \int_0^1 \frac{(\boldsymbol{\xi}_{ij}^\top \boldsymbol{\phi}_s-\boldsymbol{\xi}_{ij}^\top \boldsymbol{\phi}_t)^2}{|t-s|^{1+\alpha}}\,ds\,dt = \sum_{j=1}^d\boldsymbol{\Xi}_j^\top \mathbf{M}_{\rm{within}}\boldsymbol{\Xi}_j\,,
\end{align*}
where $\mathbf{M}_{\rm{within}}=\mathbf{I}_n\otimes\boldsymbol{\Phi}$ and $\boldsymbol{\Phi}=\int_0^1\int_0^1 (\boldsymbol{\phi}_t-\boldsymbol{\phi}_s)(\boldsymbol{\phi}_t-\boldsymbol{\phi}_s)^\top/|t-s|^{1+\alpha}\,ds\,dt$.

The matrix forms above turn the minimization in \eqref{def_whole_cost} into
\begin{align}\label{def_est}
\min_{\boldsymbol{\Xi}_1,\ldots,\boldsymbol{\Xi}_d}\sum_{j=1}^d \boldsymbol{\Xi}_j^\top (\mathbf{M}_{\rm{between}}+\lambda_{\rm prac}\mathbf{M}_{\rm{within}})\boldsymbol{\Xi}_j\,.
\end{align}
The constraints associated with \eqref{def_whole_cost} also have a matrix form. Let $\mathbf{1}_n$ be the vector of $n$ ones and set $\mathbf{c}_{mn}=\mathbf{1}_n\otimes\int_0^1\boldsymbol{\phi}_t\,dt$. By orthonormality of $\{\phi_\ell\}_{\ell=1}^m$, the normalization constraints become $\boldsymbol{\Xi}_{j}^\top\boldsymbol{\Xi}_{\ell}=n\mathds{1}\{j=\ell\}$ for $j,\ell=1,\ldots,d$, while orthogonality to constant functions becomes $\boldsymbol{\Xi}_{j}^\top\mathbf{c}_{mn}=0$ for $j=1,\ldots,d$. Minimizing~\eqref{def_est} subject to these constraints yields eigenvectors of
\begin{align}\label{def_eig}
(\mathbf{M}_{\rm{between}}+\lambda_{\rm prac}\mathbf{M}_{\rm{within}})\boldsymbol{\Xi}_j = \zeta_{j+1,mn}\boldsymbol{\Xi}_{j}\,,    
\end{align} 
where $\zeta_{j+1,mn}$ is the eigenvalue associated with $\boldsymbol{\Xi}_j$, for $j=1,\ldots,d$. The first eigenvalue, $\zeta_{1,mn}=0$, corresponds to the common constant function; the eigenvalues are ordered as $\zeta_{1,mn}\leq\zeta_{2,mn}\leq\ldots\leq\zeta_{d+1,mn}$.

In classical LE, the first eigenvector has eigenvalue zero and is discarded because it maps all individuals to the same point. The same issue arises here: a function that equals the same constant $c$ for every individual and every $t\in[0,1]$ lies in $\mathrm{span}\{1\}$ and satisfies $\mathbf{M}_{\rm{between}}\boldsymbol{\Xi}_1=\mathbf{M}_{\rm{within}}\boldsymbol{\Xi}_1=0$. Thus, it gives $\zeta_{1,mn}=0$ in~\eqref{def_eig}. Since the assumed basis span contains the constant function, we discard the first eigenvector and use $\boldsymbol{\Xi}_1,\ldots,\boldsymbol{\Xi}_d$, corresponding to the second through $(d+1)$st smallest eigenvalues. They yield the $d$-dimensional functional representations $\mathbf{Z}_i=(Z_{i1},\ldots,Z_{id})^\top$ through $(Z_{1j}(t),\ldots,Z_{nj}(t))^\top=(\mathbf{I}_n\otimes\boldsymbol{\phi}_t^\top)\boldsymbol{\Xi}_j$ for $j=1,\ldots,d$ and $t\in[0,1]$. 
Although the fractional Sobolev penalty does not always rule out common nonconstant functions, these can be readily excluded by checking for between-individual variation.

If the observations $\mathbf{X}_i(t)$ are unevenly distributed in $\mathbb{M}(t)$, solving~\eqref{def_eig} may yield erratic representations. This reflects the dependence of the limiting operator on the density of $\mathbf{X}(t)$ on $\mathbb{M}(t)$; see Section~\ref{sc_theory}. To mitigate this effect, we adapt the normalization used in classical LE \citep{VonLuxburg2007} and solve the generalized eigenvalue problem
\begin{align}\label{def_geig}
(\mathbf{M}_{\rm{between}}+\lambda_{\rm prac}\mathbf{M}_{\rm{within}})\boldsymbol{\Xi}_j^{\rm{norm}} = \zeta_{j+1,mn}^{\rm{norm}}\mathbf{D}_{\rm{int}}\boldsymbol{\Xi}_{j}^{\rm{norm}}\,,        
\end{align} 
where $\mathbf{D}_{\rm{int}}=\int_0^1(\mathbf{I}_n \otimes \boldsymbol{\phi}_t)\mathbf{D}_t (\mathbf{I}_n \otimes \boldsymbol{\phi}_t^\top)\,dt>0$. The generalized eigenvector constraints are then $(\boldsymbol{\Xi}_{j}^{\rm{norm}})^\top\mathbf{D}_{\rm{int}}\boldsymbol{\Xi}_{\ell}^{\rm{norm}}=n\mathds{1}\{j=\ell\}$,
for $j,\ell=1,\ldots,d$, and $(\boldsymbol{\Xi}_{j}^{\rm{norm}})^\top\mathbf{D}_{\rm{int}}\mathbf{c}_{mn}=0$, for $j=1,\ldots,d$. The rescaling factor $n$ is aligned with the normalization for $\boldsymbol{\Xi}_j$. Both solutions of~\eqref{def_eig} and \eqref{def_geig} will be evaluated in our experiments.

\begin{rem}\label{Rem_1}
In classical LE for high-dimensional vectors, the generalized eigenvalue problem is equivalent to using the normalized graph Laplacian \citep{VonLuxburg2007}. However, this equivalence does not carry over to our setting: replacing $\mathbf{L}_t$ with $\mathbf{I}_n-\mathbf{D}_t^{-1}\mathbf{W}_t$ does not yield~\eqref{def_geig}, because of the integration over $t$ and the within-individual term $\mathbf{M}_{\rm{within}}$. Our experiments show that the weighting in~\eqref{def_geig} is effective when observations are unevenly distributed across the manifold.
\end{rem}

\subsection{Out-of-sample Extrapolation}\label{sc_com_oos} 
Suppose a new observation $\mathbf{X}_{n+1}$ is drawn independently from the same distribution as $\mathbf{X}_1,\ldots,\mathbf{X}_n$. Repeating the procedure in Section~\ref{sc_com_within} with all $n+1$ observations to obtain $\mathbf{Z}_{n+1}$ would be computationally costly. We therefore adapt the Nystr\"{o}m approach \citep{Fowlkes2004} to obtain an out-of-sample representation efficiently, as follows.

We first extend $\mathbf{G}_t$ by adding a row and column for $\mathbf{X}_{n+1}(t)$. For $i=1,\ldots,n$, set $\mathbf{G}_t^{n+1}(n+1,i)=\mathbf{G}_t^{n+1}(i,n+1)=1$ if $\mathbf{X}_i(t)$ is among the $k$ nearest neighbors of $\mathbf{X}_{n+1}(t)$, and $0$ otherwise. Let $\mathbf{W}_t^{n+1}$, $\mathbf{M}_{\rm{between}}^{n+1}$, and $\mathbf{M}_{\rm{within}}^{n+1}$ denote the corresponding matrices for the augmented sample. In analogy with~\eqref{def_eig}, consider
\begin{align}\label{eq_extra_1} 
(\mathbf{M}_{\rm{between}}^{n+1}+\lambda_{\rm prac}\mathbf{M}_{\rm{within}}^{n+1})\boldsymbol{\Xi}_j^{n+1} = \zeta_{j+1,mn}\boldsymbol{\Xi}_{j}^{n+1}\,,    
\end{align}
where $\boldsymbol{\Xi}_{j}^{n+1}=(\boldsymbol{\Xi}_{j}^\top,\boldsymbol{\xi}_{(n+1)j}^\top)^\top$. Recomputing the full eigenvectors would be costly and could change the representations of the original observations.

To avoid solving this $m(n+1)$-dimensional eigenvalue problem, we retain the eigenvalues $\zeta_{j+1,mn}$ and eigenvectors $\boldsymbol{\Xi}_j$ obtained from~\eqref{def_eig} for $j=1,\ldots,d$. We represent the new observation by $\mathbf{Z}_{n+1}=(Z_{(n+1)1},\ldots,Z_{(n+1)d})^\top$, where $Z_{(n+1)j}(t)=\boldsymbol{\xi}_{(n+1)j}^\top\boldsymbol{\phi}_t$. Isolating the block of~\eqref{eq_extra_1} associated with $\boldsymbol{\xi}_{(n+1)j}$ gives
\begin{align*}
\{\mathbf{D}_{m,n+1} + \lambda_{\rm prac} \boldsymbol{\Phi}-\zeta_{j+1,mn}\mathbf{I}_m\}\boldsymbol{\xi}_{(n+1)j} = \sum_{i=1}^n \int_0^1 \mathbf{W}_t^{n+1}(i,n+1)\boldsymbol{\phi}_t\boldsymbol{\phi}_t^\top\,dt\cdot \boldsymbol{\xi}_{ij}\,,
\end{align*}
where $\mathbf{D}_{m,n+1} = \sum_{i=1}^n\int_0^1 \mathbf{W}_t^{n+1}(i,n+1)\boldsymbol{\phi}_t\boldsymbol{\phi}_t^\top\,dt $. It follows that
\begin{align}\label{eq_extra_2}
\boldsymbol{\xi}_{(n+1)j} = \{\mathbf{D}_{m,n+1} + \lambda_{\rm prac} \boldsymbol{\Phi}-\zeta_{j+1,mn}\mathbf{I}_m\}^{-1}\Big\{\sum_{i=1}^n \int_0^1 \mathbf{W}_t^{n+1}(i,n+1)\boldsymbol{\phi}_t\boldsymbol{\phi}_t^\top\,dt\cdot \boldsymbol{\xi}_{ij}  \Big\}  \,,
\end{align}
for $j=1,\ldots,d$. Equation~\eqref{eq_extra_2} expresses $\boldsymbol{\xi}_{(n+1)j}$ in terms of the training coefficients $\{\boldsymbol{\xi}_{ij}\}_{i=1}^n$. For each coordinate $j$, we invert only an $m\times m$ matrix instead of solving an $m(n+1)$-dimensional eigenvalue problem. If this matrix is singular in a finite sample, we can then recompute the solution using all $n+1$ observations. Under the assumptions of Theorem~\ref{theo_extra}, it is invertible asymptotically.

The same construction applies to the generalized eigenvalue problem in~\eqref{def_geig}. Keeping the eigenpairs from the training sample fixed and isolating the block for the new observation, we obtain
\begin{align*}
\boldsymbol{\xi}^{\rm norm}_{(n+1)j}
=\{(1-\zeta^{\rm norm}_{j+1,mn})\mathbf{D}_{m,n+1}
+\lambda_{\rm prac}\boldsymbol{\Phi}\}^{-1}
\Big\{\sum_{i=1}^n\int_0^1\mathbf{W}_t^{n+1}(i,n+1)\boldsymbol{\phi}_t\boldsymbol{\phi}_t^\top\,dt \cdot\boldsymbol{\xi}^{\rm norm}_{ij}\Big\},
\end{align*}
for $j=1,\ldots,d$. Relative to~\eqref{eq_extra_2}, only the coefficient matrix changes: $\mathbf{D}_{m,n+1}+\lambda_{\rm prac}\boldsymbol{\Phi}-\zeta_{j+1,mn}\mathbf{I}_m$ becomes $(1-\zeta^{\rm norm}_{j+1,mn})\mathbf{D}_{m,n+1}+\lambda_{\rm prac}\boldsymbol{\Phi}$. Thus, each coordinate again requires only the inversion of an $m\times m$ matrix.

\section{Theory}\label{sc_theory}
We develop a continuum operator and convergence theory for the proposed method in the dynamic functional setting. This requires relating our empirical construction to a continuum limit; related convergence questions for vector-valued data have been studied in classical LE theory \citep{Hein2007,Belkin2008,Trillos2020,Calder2022}. Section~\ref{sc_theory_distribution} first defines the penalized dynamic Laplace-Beltrami operator, Section~\ref{sc_theory_empirical} then introduces its empirical analogs, and Section~\ref{sc_theory_consistency} finally establishes convergence rates. Our analysis focuses on the unnormalized graph Laplacian formulations in~\eqref{def_eig} and~\eqref{eq_extra_1}.

\subsection{Penalized Dynamic Laplace-Beltrami Operator}\label{sc_theory_distribution}
   
We use $\mathbb{M}(0)$ as a reference manifold for the spatial structure of $\mathbb{M}$. The following assumption relates it to $\mathbb{M}(t)$ at other domain points.

\begin{ass}\label{ass_1}
There exists a jointly $C^2$-diffeomorphism $\Psi:\mathbb{M}(0)\times[0,1]\to\mathbb{M},\Psi(y,t)=(\psi_t(y),t),$ such that, for every $t\in[0,1]$, $\psi_t:\mathbb{M}(0)\to\mathbb{M}(t)$ is a $C^2$-diffeomorphism and $\mathbf{X}(t)=\psi_t\{\mathbf{X}(0)\}$. 
\end{ass} 
Assumption~\ref{ass_1} places the randomness in the spatial position on $\mathbb{M}(0)$, while the evolution across $t$ is deterministic. Separating spatial randomness from dynamic structure is common in spatiotemporal modeling \citep{Salvana2020,Banerjee2025}. The manifolds $\mathbb{M}(t)$ are diffeomorphic, but their Riemannian properties, including angles, distances, and curvature, may differ. The assumption also resembles the flow-map representation in flow-matching generative models \citep{Lipman2022}. Here, however, the flow is part of the assumed data-generating mechanism, whereas flow matching learns a generating velocity field from data using an artificial transport time.

Let $\rho_t$ denote the density of $\mathbf{X}(t)$ on $\mathbb{M}(t)$. Assumption~\ref{ass_1} gives the following change-of-variables formula for $s\in\mathbb{M}(0)$:
\begin{align}\label{eq_cov}
\rho_t(x) \,d\nu_t(x) = \rho_0(s) \,d\nu_0(s)\,,
\end{align} 
where $x=\psi_t(s)$ and $\nu_t$ is the volume measure on $\mathbb{M}(t)$; see Section~A of the Supplementary Material for the derivation. Equation~\eqref{eq_cov} is used to establish self-adjointness and positive semi-definiteness of the penalized dynamic Laplace-Beltrami operator defined in~\eqref{def_PDLB}.

For a static Riemannian manifold $\mathbb{M}_0$ and $f:\mathbb{M}_0\to\mathbb{R}$, the uniform Laplace-Beltrami operator is $\Delta f=-\textrm{div}(\nabla f)$, where $\textrm{div}$ and $\nabla$ denote divergence and gradient. When the sampling density is nonuniform, the graph Laplacian instead converges to a density-weighted operator. For a $k$-NN graph, this operator is $\Delta_\rho f=-(2\rho)^{-1}\textrm{div}(\rho^{1-2/d}\nabla f)$, where $\rho$ is the density on the manifold \citep{Ting2010,Calder2022}.

We now define the corresponding operator on each $\mathbb{M}(t)$ using the pointwise $k$-NN graph. Recall that $W$ gives $\mathbf{W}_t(i,j)=W(\mathbf{X}_i(t),\mathbf{X}_j(t))$ when the two observations are connected in $\mathbf{G}_t$. Our theory focuses on $\mathbf{G}_t=\mathbf{G}_{k\textrm{NN},t}$; computation also includes the MST graph to ensure connectivity. The weighted dynamic Laplace-Beltrami operator is defined as  $$\Delta_{\rho_t}\mu(\cdot,t)=-\{2\rho_t(\cdot)\}^{-1}\textrm{div}_{\mathbb{M}(t)}\{\rho_t^{1-2/d}(\cdot)\nabla_{\mathbb{M}(t)}\mu(\cdot,t)\}$$ for 
 $\mu(\cdot,t):\mathbb{M}(t)\to\mathbb{R}$, where subscripts $\mathbb{M}(t)$ identify operators on the manifold at $t$.
 To make $\Delta_{\rho_t}$ well defined, we require a uniform lower bound on $\rho_t$. More specifically, we impose the following assumptions, adapted from graph Laplacian theory \citep{Trillos2020,Calder2022}.

\begin{ass}\label{ass_2}
There exists a uniform constant $C_0>1$ such that $1/C_0<\rho_t(x)<C_0$, for all $x\in\mathbb{M}(t)$ and $t\in[0,1]$. When expressed in local normal
coordinates, $\rho_t$ has the second derivative that is Lipschitz continuous uniformly for $t\in[0,1]$.
\end{ass}
\begin{ass}\label{ass_3}
For all $t\in[0,1]$, $\mathbb{M}(t)$ is a closed, connected and orientable Riemannian manifold.
\end{ass} 
\begin{ass}\label{ass_4}
The weighting function $W$ satisfies $W(x_1,x_2) = \eta(\|x_1-x_2\|_{\mathbb{R}^D}/\sigma_b)$, where $\eta:[0,\infty)\to[0,\infty)$ is a non-increasing, nonzero, and Lipschitz continuous function supported on $[0,1]$.
\end{ass} 
For $\mu_1,\mu_2:\mathbb{M}\to\mathbb{R}$, we define the inner product $$\langle\mu_1,\mu_2\rangle_{\mathbb{L}^2(\mathbb{M})}=\int_0^1\int_{\mathbb{M}(t)} \mu_1(x,t)\mu_2(x,t)\rho_t(x)\,d\nu_t(x)\,dt\,.$$ The space $\mathbb{L}^2(\mathbb{M})=\{\mu:\mathbb{M}\to\mathbb{R}\mid\|\mu\|_{\mathbb{L}^2(\mathbb{M})}^2=\langle\mu,\mu\rangle_{\mathbb{L}^2(\mathbb{M})}<\infty\}$ is then a Hilbert space. Let $\sigma_\eta=\int_{\mathbb{R}^d}|y_1|^2\eta(|y|)\,dy$ be the normalizing constant, where $y_1$ is the first coordinate of $y\in\mathbb{R}^d$. On a dense subspace $\mathbb{D}(\mathcal{D}_{\lambda})\subset\mathbb{L}^2(\mathbb{M})$, we define the penalized dynamic Laplace-Beltrami operator $\mathcal{D}_{\lambda}:\mathbb{D}(\mathcal{D}_{\lambda})\to\mathbb{L}^2(\mathbb{M})$ by
\begin{align}\label{def_PDLB}
\mathcal{D}_{\lambda} \mu(x,t) = \sigma_\eta \Delta_{\rho_t} \mu(x,t)+ \lambda \mathcal{R}\mu(x,t)\,,
\end{align} 
where $\lambda>0$, $\psi_s^{(-1)}$ is the inverse of $\psi_s$, and
\begin{align*}
\mathcal{R}\mu(x,t) = \int_0^1  \frac{\mu(x,t)-\mu(\psi_s\circ\psi_{t}^{(-1)}(x),s)}{|t-s|^{1+\alpha}}\,ds\,,
\end{align*}
for all $\mu\in\mathbb{D}(\mathcal{D}_{\lambda})$; Section~B of the Supplementary Material specifies the domain $\mathbb{D}(\mathcal{D}_{\lambda})$ needed for the operator's theoretical properties. The first term in~\eqref{def_PDLB} is the weighted Laplace-Beltrami operator, scaled by $\sigma_\eta$ and evaluated at each $t$, and the second term $\mathcal{R}$ arises from the within-individual cost $\mathcal{C}_{\textrm{within}}^n$. If $\mu$ is continuously differentiable in $t$ with uniformly bounded derivative, then $\mu(x,t)-\mu(\psi_s\circ\psi_t^{(-1)}(x),s)=O(|t-s|)$ for small $|t-s|$. Thus, $\mathcal{R}\mu(x,t)$ is bounded for $\alpha\in(0,1)$, motivating this range of $\alpha$. In the definition of $\mathcal{R}$, the point $x=x_t\in\mathbb{M}(t)$ is mapped to $\psi_s\circ\psi_t^{(-1)}(x)\in\mathbb{M}(s)$ so that $\mu(\psi_s\circ\psi_{t}^{(-1)}(x),s)$ is meanginful.
\begin{theo}\label{theo_PSD}
Under Assumptions~\ref{ass_1}--\ref{ass_4}, for any $\lambda>0$ and $\alpha\in(0,1)$, the penalized dynamic Laplace-Beltrami operator $\mathcal{D}_{\lambda}$ is self-adjoint, positive semi-definite, and admits discrete eigenvalues of finite multiplicity. In particular, the first eigenvalue of $\mathcal{D}_\lambda$ in ascending order is zero with multiplicity one.
\end{theo} 

The proof of Theorem~\ref{theo_PSD} is provided in Section~B of the Supplementary Material. Although these properties are shared by the classical Laplace-Beltrami operator, establishing them for $\mathcal{D}_{\lambda}$ requires spectral theory for unbounded operators and differs substantially from classical results \citep{Belkin2008}.

The nonnegative discrete spectrum in Theorem~\ref{theo_PSD} allows the following minimization problem over $\mu\in\mathbb{D}(\mathcal{D}_\lambda)$
\begin{align}\label{eq_min_energy}
&\underset{\mu}{\mathrm{min}}~\mathcal{C}_{\textrm{total}}(\mu) =2\langle \mathcal{D}_{\lambda}\mu,\mu \rangle_{\mathbb{L}^2(\mathbb{M})}\qquad~~\mathrm{s.t.}~\langle\mu,\mu \rangle_{\mathbb{L}^2(\mathbb{M})}=1, 
\end{align} 
to be solved by the eigenfunctions of $\mathcal{D}_\lambda$ associated with the smallest eigenvalues \citep{Reed2012}. Specifically, the eigenfunctions $\mu_j$ satisfy
\begin{align*}
\mu_j \in \argmin_\mu \mathcal{C}_{\textrm{total}}(\mu)\qquad~~\mathrm{s.t.}~\langle\mu,\mu \rangle_{\mathbb{L}^2(\mathbb{M})}=1,~\langle\mu,\mu_k \rangle_{\mathbb{L}^2(\mathbb{M})}=0\,,
\end{align*}
for $j=1,2,\ldots$ and $k<j$; the orthogonality condition is omitted when $j=1$. Their eigenvalues $\zeta_j$ satisfy $\mathcal{D}_\lambda\mu_j=\zeta_j\mu_j$ and are ordered as $0=\zeta_1<\zeta_2\leq\ldots$. The functional $\mathcal{C}_{\textrm{total}}$ is the Dirichlet energy associated with $\mathcal{D}_{\lambda}$ and is the continuum limit of a scaled version of $\mathcal{C}_{\textrm{total}}^n$ in~\eqref{def_whole_cost}, as detailed in the next subsection.

\subsection{Empirical Operators}\label{sc_theory_empirical}
Let $\mathcal{I}$ be the identity operator and $\mathcal{P}_m$ the projection onto $\mathrm{span}\{\phi_\ell\}_{\ell=1}^m$, where $\{\phi_\ell\}_{\ell=1}^\infty$ is an orthonormal basis of $\mathbb{L}^2([0,1])$, that is, $\mathcal{P}_m z=\sum_{\ell=1}^m\langle z,\phi_\ell\rangle_{\mathbb{L}^2([0,1])}\phi_\ell$ for $z\in\mathbb{L}^2([0,1])$. For $\mathbf{X}$ valued in $\mathbb{M}$ and $\mu\in\mathbb{D}(\mathcal{D}_\lambda)$, define $\mu_\mathbf{X}(t)=\mu(\mathbf{X}(t),t)$ for $t\in[0,1]$. The next assumption controls its regularity as a function of $t$.

\begin{ass}\label{ass_5}
The function $\mu\in\mathbb{D}(\mathcal{D}_\lambda)$ considered in Theorems~\ref{theo_main} to~\ref{theo_extra} satisfies that 
$\mu(\cdot,t):\mathbb{M}(t)\to\mathbb{R}$ is three-times continuously differentiable with uniformly bounded derivatives for $t\in[0,1]$. Let
$\widetilde{\mu}(y,t)=\mu\{\psi_t(y),t\}$. The function $\widetilde{\mu}(y,\cdot)$ is continuously differentiable with uniformly bounded derivatives for $y\in\mathbb{M}(0)$. Moreover, the basis functions $\{\phi_\ell\}_{\ell\geq1}$ are uniformly bounded on $[0,1]$, and $\sup_{y\in\mathbb{M}(0)}|\langle\widetilde{\mu}(y,\cdot),\phi_\ell\rangle_{\mathbb{L}^2([0,1])}|=O(\ell^{-r})$, for some $r>1$.
\end{ass}
The coefficient decay rate $O(\ell^{-r})$ in Assumption~\ref{ass_5} quantifies the smoothness of $\mu_\mathbf{X}$ and is commonly used in functional data analysis \citep{Hall2007,Hsing2015}.

For $z\in\mathbb{L}^2([0,1])$, the operator $\mathcal{R}$ takes the form
\begin{align*}
\mathcal{R}z(t)= \int_0^1 \frac{z(t)-z(s)}{|t-s|^{1+\alpha}} \,ds \,,
\end{align*}
for $t\in[0,1]$. Because $\mathcal{R}$ can be unbounded for nonsmooth $z$, we impose the following condition on the basis functions. The cosine Fourier basis satisfies this condition.

\begin{ass}\label{ass_6}
The finite linear span of $\{\phi_\ell\}_{\ell=1}^{\infty}$ is dense in  $H^{\alpha/2,2}([0,1];\mathbb{R})$. The basis functions $\phi_\ell$ are continuously differentiable and satisfy $\sup_{t\in[0,1]}|\phi_\ell'(t)|\leq C \ell^b$, for some constant $C>0$ and some $b<r-1$, where $r$ is specified in Assumption~\ref{ass_5}. 
\end{ass}

Define the empirical functional space $\mathbb{L}^2(\mathbb{X}_{mn})=\{\mathbf{z}=(z_1,\ldots,z_n)^\top\mid \forall i, z_i\in\textrm{span}\{\phi_\ell\}_{\ell=1}^m\}$. For $\mathbf{z}\in\mathbb{L}^2(\mathbb{X}_{mn})$, its evaluation $\mathbf{z}(t)=(z_1(t),\ldots,z_n(t))^\top$ lies in $\mathbb{R}^n$. At each $t\in[0,1]$, we define the fixed-time graph Laplacian $\mathcal{L}_{t,n}:\mathbb{R}^n\to\mathbb{R}^n$ with its $i$th component given by
\begin{align}\label{def_empirical_Laplacian}
\big(\mathcal{L}_{t,n}\mathbf{z}(t)\big)_i = \frac{1}{n} \Big( \frac{n \epsilon_d}{k} \Big)^{1+2/d}\sum_{j=1}^n \mathbf{W}_t(i,j)\{z_i(t)-z_j(t)\} \,, ~\textrm{for }t\in[0,1]\,, 
\end{align}   
where $\epsilon_d$ is the volume of the $d$-dimensional Euclidean unit ball. The operator $\mathcal{L}_{t,n}$ is the empirical analog of $\sigma_\eta\Delta_{\rho_t}$. For $\mathbf{z}=(z_1,\ldots,z_n)^\top\in\mathbb{L}^2(\mathbb{X}_{mn})$, we define the empirical counterpart of $\mathcal{D}_\lambda$ by $\mathcal{D}_{\lambda,mn}\mathbf{z}=\big((\mathcal{D}_{\lambda,mn}\mathbf{z})_1,\ldots,(\mathcal{D}_{\lambda,mn}\mathbf{z})_n\big)^\top$, where, for $t\in[0,1]$,
\begin{align}
(\mathcal{D}_{\lambda,mn} \mathbf{z})_i(t) =  \mathcal{P}_m\big(\mathcal{L}_{t,n}\mathbf{z}(t)\big)_i + \lambda \mathcal{P}_m\mathcal{R}z_i(t).
\end{align}
The projection $\mathcal{P}_m$ ensures that $\mathcal{D}_{\lambda,mn}\mathbf{z}$ remains in $\mathbb{L}^2(\mathbb{X}_{mn})$. Equip this space with the inner product
\begin{align*}
\langle \mathbf{z}_1,\mathbf{z}_2\rangle_{\mathbb{L}^2(\mathbb{X}_{mn})} = \frac{1}{n}\sum_{i=1}^n \int_0^1 (\mathbf{z}_{1})_i(t)(\mathbf{z}_{2})_i(t) \,dt\,,
\end{align*}
for $\mathbf{z}_1,\mathbf{z}_2\in\mathbb{L}^2(\mathbb{X}_{mn})$. This makes $\mathbb{L}^2(\mathbb{X}_{mn})$ an $mn$-dimensional Hilbert space. The resulting operator has the following properties.
\begin{prop}\label{prop_PSD}
For any positive integers $m,n$, $\lambda>0$ and $\alpha\in(0,1)$, the operator $\mathcal{D}_{\lambda,mn}:\mathbb{L}^2(\mathbb{X}_{mn})\to\mathbb{L}^2(\mathbb{X}_{mn})$ is self-adjoint, positive semi-definite, and admits discrete eigenvalues. If, in addition, $\textrm{span}\{\phi_\ell\}_{\ell=1}^m$ includes constant functions and the adjacency graph induced by the positive entries of $\mathbf{W}_t$ is connected for almost every $t\in[0,1]$, then the first eigenvalue of $\mathcal{D}_{\lambda,mn}$ in ascending order is zero with multiplicity one.
\end{prop} 
The proof of Proposition~\ref{prop_PSD} is provided in Section~C of the Supplementary Material. To connect $\mathcal{D}_{\lambda,mn}$ with the computation of $\mathbf{Z}_i$, we first use the self-adjointness of $\mathcal{P}_m$ to obtain
\begin{align*}
\langle \mathcal{D}_{\lambda,mn} \mathbf{z},\mathbf{z}\rangle_{\mathbb{L}^2(\mathbb{X}_{mn})} &=  \langle\mathcal{L}_{\cdot,n}\mathbf{z}(\cdot),\mathbf{z}(\cdot)\rangle_{\mathbb{L}^2(\mathbb{X}_{mn})} +\lambda\langle\mathcal{R}\mathbf{z}, \mathbf{z}\rangle_{\mathbb{L}^2(\mathbb{X}_{mn})}\,.
\end{align*}
For $\mathbf{z}_1,\ldots,\mathbf{z}_d\in\mathbb{L}^2(\mathbb{X}_{mn})$, write $(\mathbf{z}_j)_i(t)=Z_{ij}(t)$, and orthonormality of $\{\phi_\ell\}_{\ell=1}^m$ leads to $\langle\mathbf{z}_j,\mathbf{z}_\ell\rangle_{\mathbb{L}^2(\mathbb{X}_{mn})}=n^{-1}\boldsymbol{\Xi}_j^\top\boldsymbol{\Xi}_\ell=\mathds{1}\{j=\ell\}$ and
\begin{align}\label{empirical_energy}
\sum_{j=1}^d\langle \mathcal{D}_{\lambda,mn} \mathbf{z}_j,\mathbf{z}_j\rangle_{\mathbb{L}^2(\mathbb{X}_{mn})}=\sum_{j=1}^d \boldsymbol{\Xi}_j^\top \Big(\frac{\epsilon_d^{1+2/d}}{n^{1-2/d}k^{1+2/d}}\mathbf{M}_{\rm{between}}+\frac{\lambda}{2n}\mathbf{M}_{\rm{within}}\Big)\boldsymbol{\Xi}_j\,. 
\end{align} 
Now we set
\begin{align}\label{eq_lambda_order}
\lambda_{\rm prac} =\frac{k^{1+2/d}}{2\epsilon_d^{1+2/d}n^{2/d}} \lambda.
\end{align}
With this choice, minimizing the right-hand side of~\eqref{empirical_energy} is equivalent to~\eqref{def_est}. Thus, minimizing $\sum_{j=1}^d\langle\mathcal{D}_{\lambda,mn}\mathbf{z}_j,\mathbf{z}_j\rangle_{\mathbb{L}^2(\mathbb{X}_{mn})}$ under the eigenvector constraints recovers the computed representations $\mathbf{Z}_i$. Comparing this with~\eqref{eq_min_energy}, we see that $\mathcal{D}_{\lambda,mn}$ is indeed the empirical counterpart of $\mathcal{D}_\lambda$.

\subsection{Convergence Rates}\label{sc_theory_consistency}

We first ask whether the empirical operator $\mathcal{D}_{\lambda,mn}$ approaches the continuum operator $\mathcal{D}_\lambda$ in certain sense. For $\mu\in\mathbb{D}(\mathcal{D}_\lambda)$ and $t\in[0,1]$, let $\mu_{\mathbf{X}}(t)=\big(\mu_{\mathbf{X}_1}(t),\ldots,\mu_{\mathbf{X}_n}(t)\big)^\top=\big(\mu(\mathbf{X}_1(t),t),\ldots,\mu(\mathbf{X}_n(t),t)\big)^\top$. Then $\mathcal{P}_m\mu_{\mathbf{X}}(\cdot)\in\mathbb{L}^2(\mathbb{X}_{mn})$. We measure the discrepancy between the two operators by $\|\mathcal{D}_{\lambda,mn}\mathcal{P}_m\mu_{\mathbf{X}}-\mathcal{P}_m\mathcal{D}_\lambda\mu_{\mathbf{X}}\|_{\mathbb{L}^2(\mathbb{X}_{mn})}$. To specify the graph scale, let $\epsilon_k(x)=\min\{\epsilon>0\mid \sum_{i=1}^n\mathds{1}\{\|\mathbf{X}_i(t)-x\|_{\mathbb{R}^D}\in(0,\epsilon]\}\geq k\}$ and $r_k(x,y)=\max\{\epsilon_k(x),\epsilon_k(y)\}$. In the following theorem, we use $r_k(x_1,x_2)$ to set $\sigma_b$ in the weight $W(x_1,x_2)=\eta(\|x_1-x_2\|_{\mathbb{R}^D}/\sigma_b)$ from Assumption~\ref{ass_4}.
 
\begin{theo}\label{theo_main}
Under Assumptions~\ref{ass_1}--\ref{ass_6}, setting $k\asymp n^{4/(d+4)}\{\log(n)\}^{d/(d+4)}$ in the $k$-NN adjacency graph and $\sigma_{b} =\sigma_{b,ij}(t) = r_k(\mathbf{X}_i(t),\mathbf{X}_j(t))$ in the weight $W_t(i,j)$, for any $\mu\in\mathbb{D}(\mathcal{D}_\lambda)$ satisfying Assumption~\ref{ass_5}, we have
\begin{align*}
&\|\mathcal{D}_{\lambda,mn}\mathcal{P}_m\mu_{\mathbf{X}}-\mathcal{P}_m\mathcal{D}_\lambda\mu_{\mathbf{X}}\|_{\mathbb{L}^2(\mathbb{X}_{mn})} =O_p(\mathcal{E}_{mn})\,,
\end{align*}
where 
\begin{align}\label{eq_en}
\mathcal{E}_{mn}=\Big\{\frac{\log(n)}{n}\Big\}^{1/(d+4)}+\Big[\Big\{\frac{n}{\log(n)}\Big\}^{2/(d+4)}+m^b\Big]m^{1-r}\,.
\end{align}
\end{theo}

The proof of Theorem~\ref{theo_main} is provided in Section~D of the Supplementary Material. The result provides an $\mathbb{L}^2(\mathbb{X}_{mn})$ convergencerate in probability for the empirical operator applied to a smooth $\mu$ on $\mathbb{M}$. The projections $\mathcal{P}_m$ ensure that the quantities being compared belong to the empirical functional space and reflect the basis approximation used in computation. This setting also involves the smoothness operator $\mathcal{R}$ and variation over $t$, which are distinct from standard graph Laplacian convergence results. The rate depends on $r>1$ in Assumption~\ref{ass_5}: larger $r$ means faster decay of the basis coefficients of $\mu_\mathbf{X}(\cdot)$ and hence a smaller approximation error. When $r$ is closer to one, $m$ must grow sufficiently fast for $\{n/\log(n)\}^{2/(d+4)}m^{1-r}\to0$.

Theorem~\ref{theo_main} also informs the scale of the practical tuning parameter. Ignoring the logarithmic factor, its choice $k\asymp n^{4/(d+4)}$ and~\eqref{eq_lambda_order} give $\lambda_{\rm prac}\asymp n^{2/(d+4)}$. We next move from convergence of the operators on smooth functions to convergence of their eigenvalues and eigenspaces.
 
\begin{theo}\label{theo_eigen} 
Suppose that Assumptions~\ref{ass_1}--\ref{ass_6} hold, and set $k\asymp n^{4/(d+4)}\{\log(n)\}^{d/(d+4)}$ in the $k$-NN adjacency graph and $\sigma_{b} =\sigma_{b,ij}(t) = r_k(\mathbf{X}_i(t),\mathbf{X}_j(t))$ in the weight $W_t(i,j)$.
Let $\hat\zeta_{1,mn}\leq\cdots\leq\hat\zeta_{mn,mn}$ denote the eigenvalues of \(\mathcal D_{\lambda,mn}\) counted with multiplicity. For any fixed continuum eigenvalue $\zeta_q$ of $\mathcal{D}_{\lambda}$ of multiplicity $r_q$, where $q$ is its first index in the ordered spectrum, let $\{\mu_{q1},\ldots,\mu_{qr_q}\}$ be an orthonormal basis for its eigenspace. For $\ell=1,\ldots,r_q$, define
$\hat\zeta_{q\ell,mn}=\hat\zeta_{q+\ell-1,mn}$ and choose corresponding orthonormal eigenfunctions $\mu_{q\ell,mn}$ of $\mathcal D_{\lambda,mn}$. Define $\mathbb{H}_{q,mn}=\operatorname{span}\{\mathcal{P}_m\mu_{q1,\mathbf{X}},\ldots,\mathcal{P}_m\mu_{qr_q,\mathbf{X}}\}$ and $\widehat{\mathbb{H}}_{q,mn}=\operatorname{span}\{\mu_{q1,mn},\ldots,\mu_{qr_q,mn}\}$. If $\mathcal{E}_{mn}\to 0$, then we have 
\begin{align*}
	\max_{1\leq\ell\leq r_q}|\hat{\zeta}_{q\ell,mn}-\zeta_q|=O_p(\mathcal{E}_{mn}),~\textrm{and}~\sup_{\substack{\hat{v}\in\widehat{\mathbb{H}}_{q,mn}\\
			\|\hat{v}\|_{\mathbb{L}^2(\mathbb{X}_{mn})}=1}}
	\ \inf_{\substack{v\in\mathbb{H}_{q,mn}\\
			\|v\|_{\mathbb{L}^2(\mathbb{X}_{mn})}=1}}
	\|\hat{v}-v\|_{\mathbb{L}^2(\mathbb{X}_{mn})}
	=O_p(\mathcal{E}_{mn}).
\end{align*} 
\end{theo}

Section~E of the Supplementary Material proves Theorem~\ref{theo_eigen}. It shows that both the eigenvalues and the corresponding eigenspaces converge at rate $O_p(\mathcal{E}_{mn})$. Comparing the spectra requires care because the empirical and continuum operators act on different function spaces, and the empirical space changes as $m,n\to\infty$. The proof overcomes this technical difficulty by combining compactness from the spatial graph energy and the temporal penalty with min--max comparisons and residual estimates.

Finally, we study the out-of-sample extrapolation in~\eqref{eq_extra_2}. The question is whether each coordinate of $\mathbf{Z}_{n+1}$ approximates the corresponding continuum eigenfunction along the new trajectory. The following theorem gives a rate for this approximation.
\begin{theo}\label{theo_extra}
Assume the same assumptions of Theorem~\ref{theo_main}. For any $j=1,\ldots,d$, suppose that $\zeta_{j+1}$ is a simple eigenvalue of $\mathcal{D}_\lambda$, with a unit-norm eigenfunction $\mu_{j+1}$ satisfying Assumption~\ref{ass_5}. Then, for a $\mathbf{X}_{n+1}$ that is iid to $\{\mathbf{X}_1,\ldots,\mathbf{X}_{n}\}$, with probability tending to one over the training sample, the inverse in~\eqref{eq_extra_2} exists for every trajectory $\mathbf{X}_{n+1}(t)=\psi_t(y)$, $y\in\mathbb{M}(0)$. Moreover, for any $j=1,\ldots,d$, up to a sign choice of $Z_{(n+1)j}$, we have
\begin{align*}
\|Z_{(n+1)j}-\mu_{j+1,\mathbf{X}_{n+1}}\|_{\mathbb{L}^2([0,1])}
=O_p(\mathcal{E}_{mn}),
\end{align*}
where the last probability statement is with respect to both the training sample and the new observation. 
\end{theo}

The proof is given in Section~F of the Supplementary Material. We see that the out-of-sample coordinate achieves the same $O_p(\mathcal{E}_{mn})$ rate as the operator, eigenvalue, and eigenspace results above.

\section{Simulation Studies}\label{sc_sim}

\subsection{Simulation Configurations}
We evaluate the finite-sample performance of the proposed dynamic manifold learning framework (DyMa) in fully simulated and semi-simulated settings. We study two variants: unnormalized DyMa (DyMa-U), based on the eigenvalue problem in~\eqref{def_eig}, and normalized DyMa (DyMa-N), based on the generalized eigenvalue problem in~\eqref{def_geig}. We compare them with multivariate functional principal component analysis (mFPCA) \citep{Happ2018}, standard Laplacian eigenmaps (LE) \citep{Belkin2003}, and uniform manifold approximation and projection (UMAP) \citep{McInnes2018}. Because LE and UMAP are designed for vector inputs, we apply them to vectorized functional observations. Section~G of the Supplementary Material provides the implementation and data-generation details.

We first presmooth each discretely observed trajectory on $[0,1]$ using local-linear smoothing \citep{Fan1996}. All methods then produce a seven-dimensional representation for each subject, for a fair comparison. We choose this dimension to balance flexibility and computation (in preliminary studies, performance was stable across dimensions from $5$ to $15$). For DyMa-U and DyMa-N, we use seven cubic B-spline basis functions, locally scaled Gaussian weights \citep{ZelnikManor2004} with a scaling factor of $0.5$, and $\alpha=0.1$ in the within-individual penalty. The seven basis coefficients of the first nontrivial functional component, associated with the second-smallest eigenvalue, form the subject-level representation. 
The remaining parameter settings are provided in Section~G.1 of the Supplementary Material.


In each study, we generate observations from two groups on an underlying dynamic Riemannian manifold and evaluate the resulting representations through clustering and classification. The sample contains $220$ subjects with $110$ in each group. We observe each trajectory on an equally spaced grid over $[0,1]$: 64 points in the fully simulated settings and 25 in the semi-simulated setting. In both cases, the ambient dimension is $D=50$, and we add independent Gaussian noise to each noise-free trajectory at every observation point.

For clustering, we standardize each coordinate of the seven-dimensional representations across subjects to have zero mean and unit variance. We then apply $K$-means with two clusters and compare the assignments with the true group labels using the adjusted Rand index (ARI) \citep{Hubert1985}. The ARI ranges from $-0.5$ to $1$ with larger values indicating better agreement.
For classification, we use 10-fold cross-validation. In each split, we fit the dimension-reduction method and a logistic regression classifier on nine folds. We map the held-out fold into the learned low-dimensional space using the corresponding out-of-sample extrapolation method and obtain predicted class probabilities. We calculate the area under the receiver operating characteristic (ROC) curve (AUC) from the pooled out-of-sample predictions.
 
\subsection{Results under Fully Simulated Data}

\begin{figure}[!htbp]
    \centering
    \includegraphics[width=0.96\linewidth]{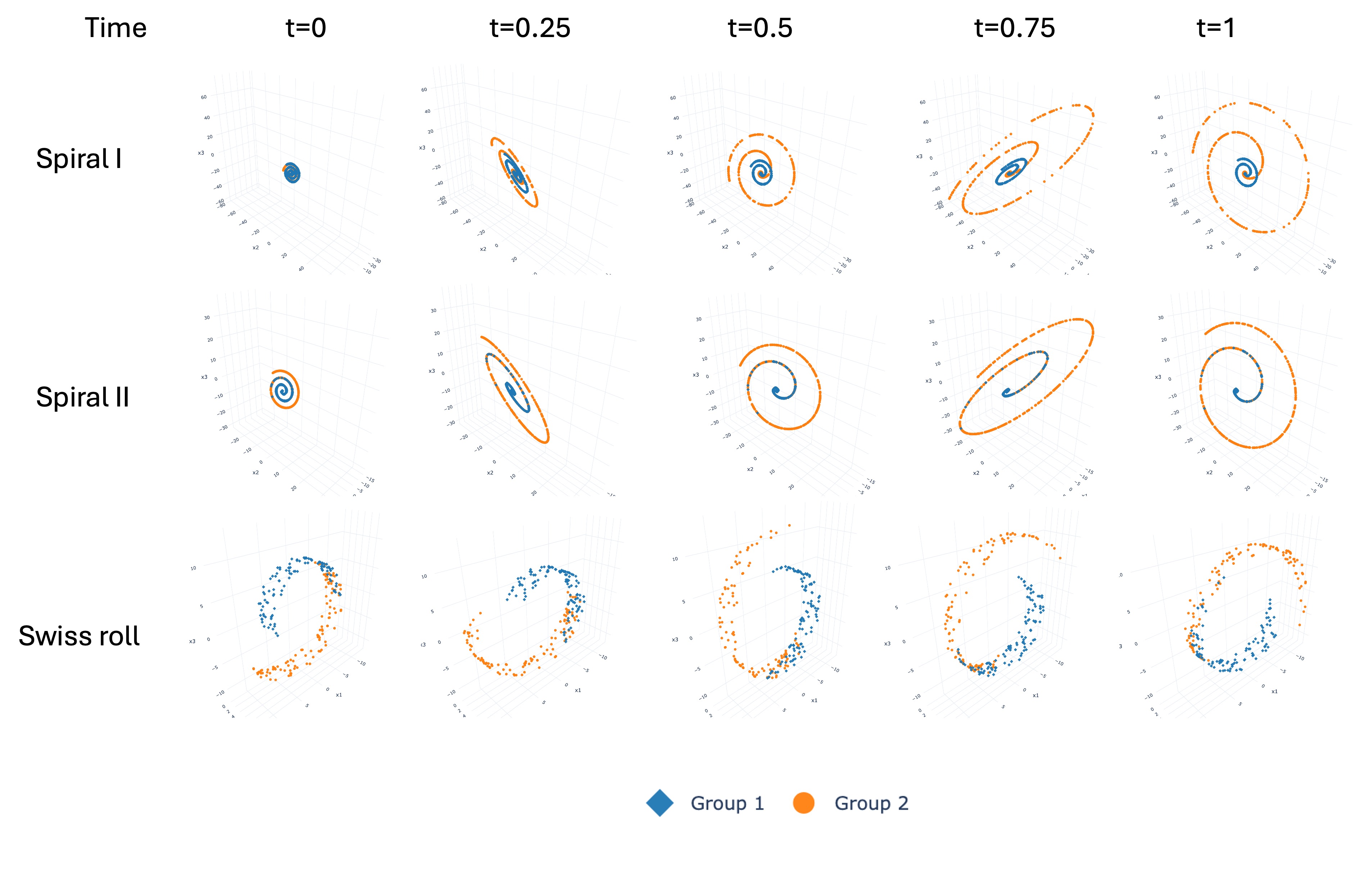}
    \caption{
Representative observations from the two groups under the three fully simulated settings: Spiral I, Spiral II, and Swiss roll.
The manifolds are displayed with $D=3$ for visualization.
} 
    \label{fig:full_simu_plot}
\end{figure}

We consider three fully simulated settings based on dynamic spirals and Swiss rolls. Each begins with a manifold at $t=0$ and applies a smooth deformation over $t\in[0,1]$, allowing us to assess whether DyMa recovers group structure as the manifold geometry changes. In the setting Spiral I, the groups follow separate dynamic spirals governed by different manifold maps. 
This setting violates Assumption~\ref{ass_1} and allows us to assess the robustness of the proposed method under conditions not covered by our theory.
In the setting Spiral II, the groups share one dynamic spiral but have different, overlapping distributions along it. The Swiss-roll setting similarly places the groups in different, overlapping regions of a shared dynamic Swiss roll, with a common temporal deformation. Spiral II and Swiss roll both satisfy Assumption~\ref{ass_1}. Figure~\ref{fig:full_simu_plot} shows representative observations with the manifolds displayed in $D=3$ for visualization.

\begin{table}[t!bp]
\centering
\caption{
Performance of all methods under fully simulated and semi-simulated settings. The values are means (standard deviations) over 100 replications of ARI and AUC for the clustering (Clu.) and classification (Cla.) tasks, respectively with the highest mean in each row shown in bold. 
}
\resizebox*{\linewidth}{!}{
\begin{tabular}{llccccc}
\toprule[1.5pt]
Setting & Task & DyMa-U & DyMa-N & mFPCA & LE & UMAP \\
\midrule[1.5pt]
& \multicolumn{6}{c}{Fully Simulated Data} \\
\multirow{2}{*}{Spiral I} & Clu.& \textbf{0.19 (0.08)} & \textbf{0.19 (0.06)} & 0.03 (0.02) & 0.02 (0.04) & 0.01 (0.03) \\
 & Cla. & \textbf{0.86 (0.03)} & \textbf{0.86 (0.03)} & 0.54 (0.05) & 0.83 (0.03) & 0.72 (0.06) \\
\multirow{2}{*}{Spiral II} & Clu. & \textbf{0.61 (0.07)} & \textbf{0.61 (0.07)} & 0.11 (0.05) & 0.03 (0.08) & 0.36 (0.20) \\
 & Cla. & 0.93 (0.02) & 0.94 (0.02) & 0.62 (0.09) & \textbf{0.95 (0.02)} & \textbf{0.95 (0.01)} \\
\multirow{2}{*}{Swiss roll} & Clu. & \textbf{0.47 (0.08)} & \textbf{0.47 (0.08)} & 0.16 (0.17) & 0.08 (0.10) & 0.30 (0.18) \\
 & Cla. & \textbf{0.96 (0.02)} & \textbf{0.96 (0.02)} & 0.94 (0.02) & 0.95 (0.02) & 0.95 (0.01) \\
\midrule[1.5pt]
& \multicolumn{6}{c}{Semi-simulated Data} \\
\multirow{2}{*}{MNIST (4)} & Clu.& \textbf{0.54 (0.14)} & 0.45 (0.22) & 0.09 (0.22) & -0.00 (0.00) & -0.00 (0.01) \\
 & Cla. & \textbf{0.90 (0.04)} & \textbf{0.90 (0.04)} & 0.83 (0.11) & 0.49 (0.05) & 0.51 (0.05) \\
\multirow{2}{*}{MNIST (8)} & Clu. & \textbf{0.54 (0.12)} & \textbf{0.54 (0.11)} & -0.00 (0.01) & -0.00 (0.00) & 0.00 (0.01) \\
 & Cla. & \textbf{0.91 (0.04)} & \textbf{0.91 (0.04)} & 0.88 (0.07) & 0.48 (0.05) & 0.50 (0.05) \\
\bottomrule[1.5pt]
\end{tabular}
}
\label{tab:simures}
\end{table}

The upper panel of Table~\ref{tab:simures} reports results over 100 repetitions. DyMa-U and DyMa-N perform similarly in all three settings, suggesting that normalization has little effect here. For clustering, both variants achieve the highest ARIs throughout. Their advantage may reflect DyMa's ability to model changing neighborhoods while encouraging smooth representations over time. By comparison, mFPCA captures dominant linear variation, which need not follow the group structure on a nonlinear manifold. LE and UMAP learn a static geometry from vectorized trajectories and do not explicitly represent changes in local neighborhoods.

In classification, DyMa remains competitive, although the differences between methods are smaller. It performs clearly better than other methods in Spiral I.
In Spiral II, DyMa, LE, and UMAP have similar AUCs, while mFPCA performs worst. All five methods perform similarly for the Swiss roll. The contrast with clustering is understandable: \(K\)-means depends on how clearly the representation separates the groups, whereas logistic regression uses the labels to find a discriminative direction even from a geometrically distorted representation. 

\subsection{Results under Semi-Simulated Data}

We next evaluate the five methods using MNIST images of a selected digit, such as $4$ \citep{LeCun1998}, to construct semi-simulated functional observations. Each observation combines a stable signal that distinguishes the groups with transient variation unrelated to group membership. This setting assesses whether the methods can recover the group signal despite changing nuisance variation.


The lower panel of Table~\ref{tab:simures} reports results over 100 repetitions with digit $4$. The two DyMa variants perform similarly and outperform the comparison methods in both tasks. In clustering, mFPCA, LE, and UMAP have ARIs near zero, indicating little separation of the groups. In classification, LE and UMAP have AUCs near the chance level of $0.5$. mFPCA retains some group information with a mean AUC of $0.83$, but remains below DyMa. These results suggest that tracking changes in local geometry helps separate the stable group signal from transient nuisance variation. Repeating the experiment with digit $8$ gives a similar pattern, as shown in Table~\ref{tab:simures}.

\section{Real Data Application}\label{sc_real}

We apply DyMa to publicly available resting-state MEG data collected from individuals with Alzheimer's disease (AD) and cognitively normal (CN) controls \citep{kudo2024neuro}. After preprocessing and exclusions, the analysis includes 75 individuals with AD and 61 CN controls.
Section~H of the Supplementary Material provides preprocessing details and additional results. Each participant is represented by a $68$-dimensional functional curve with frequency as the function domain.
We examine whether DyMa captures differences between the groups that vary with frequency and whether the resulting representations reveal interpretable patterns across frequency bands and brain regions. 

\begin{figure}[!htbp]
    \centering
    \includegraphics[width=0.9\linewidth]{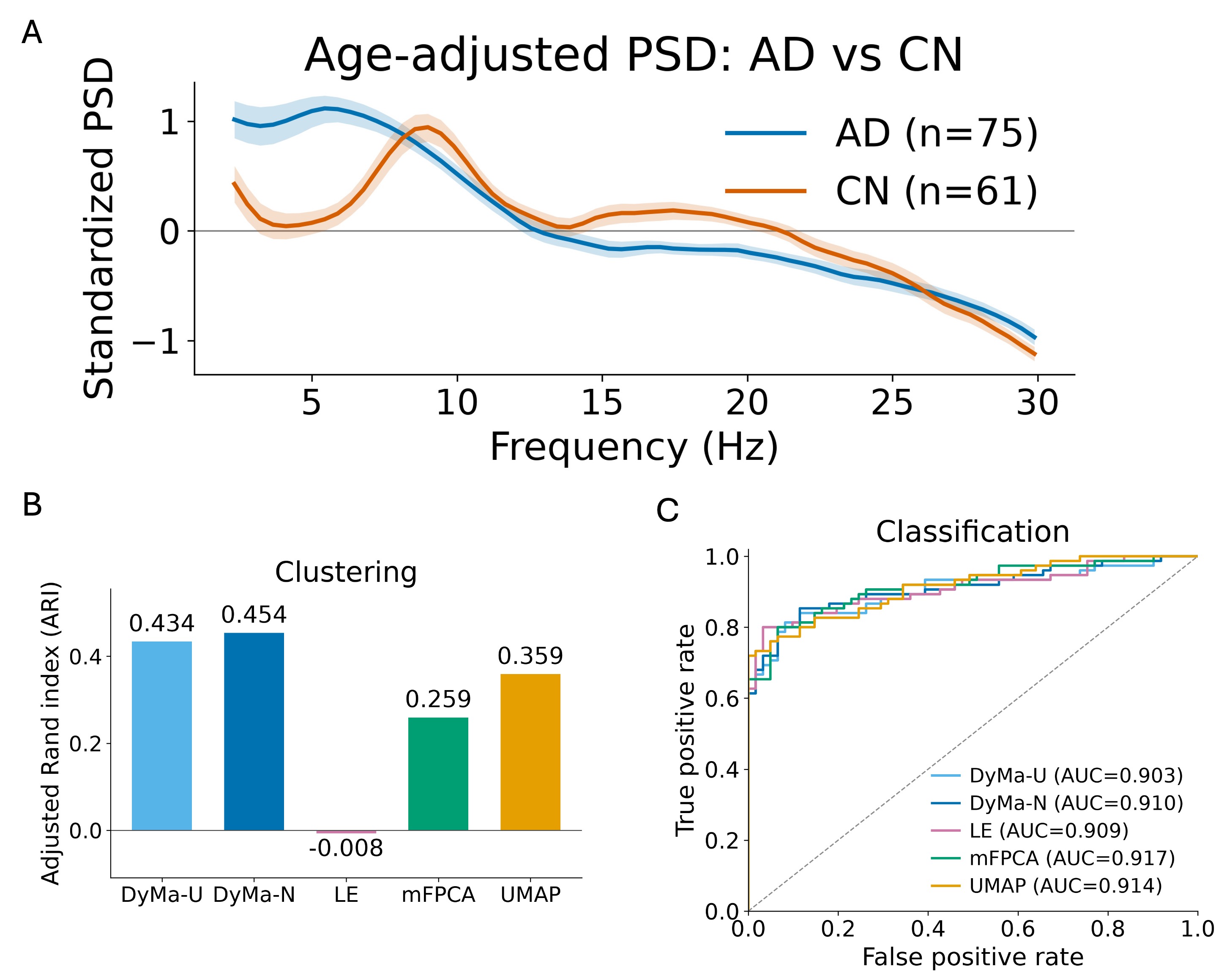}
    \caption{
    \textbf{A:} Average standardized and age-adjusted PSD curves for the AD and CN groups. 
    Shaded regions indicate pointwise 95\% bootstrap confidence intervals.
    \textbf{B:} Clustering performance of all methods measured by the ARI.
    \textbf{C:} ROC curves and corresponding AUCs for the five methods, based on out-of-fold predictions from 10-fold cross-validation.
}
    \label{fig:ADcmp}
\end{figure}

 As age differs significantly between the AD and CN groups (Welch's $t$-test, $p=1.91\times10^{-7}$),  we first adjust the PSD curves for age. We analyze frequencies from 2 to 30 Hz, spanning the delta (2--4 Hz), theta (4--8 Hz), alpha (8--12 Hz), and beta (12--30 Hz) bands. Within each participant and cortical region,  the adjusted curves are robustly standardized across frequencies. Figure~\ref{fig:ADcmp}A shows the resulting PSD curves: AD curves tend to lie above CN curves at low frequencies and below them at high frequencies.

We apply DyMa-U, DyMa-N, LE, mFPCA, and UMAP with the same configurations used in the simulations. Clustering and classification follow the evaluation procedures in Section~\ref{sc_sim}, 
but the classification models also include age as a predictor.
Figure~\ref{fig:ADcmp}B and C show the results. 
For clustering, DyMa-N achieves the highest clustering ARI ($0.454$), followed by DyMa-U ($0.434$), UMAP ($0.359$), and mFPCA ($0.259$). LE has an ARI of $-0.008$, indicating little agreement between its clusters and the diagnostic groups. For classification, all five methods perform comparably. In summary, DyMa yields clearer group separation in unsupervised clustering while retaining similar classification performance.

\begin{figure}[!htbp]
    \centering
    \includegraphics[width=0.96\linewidth]{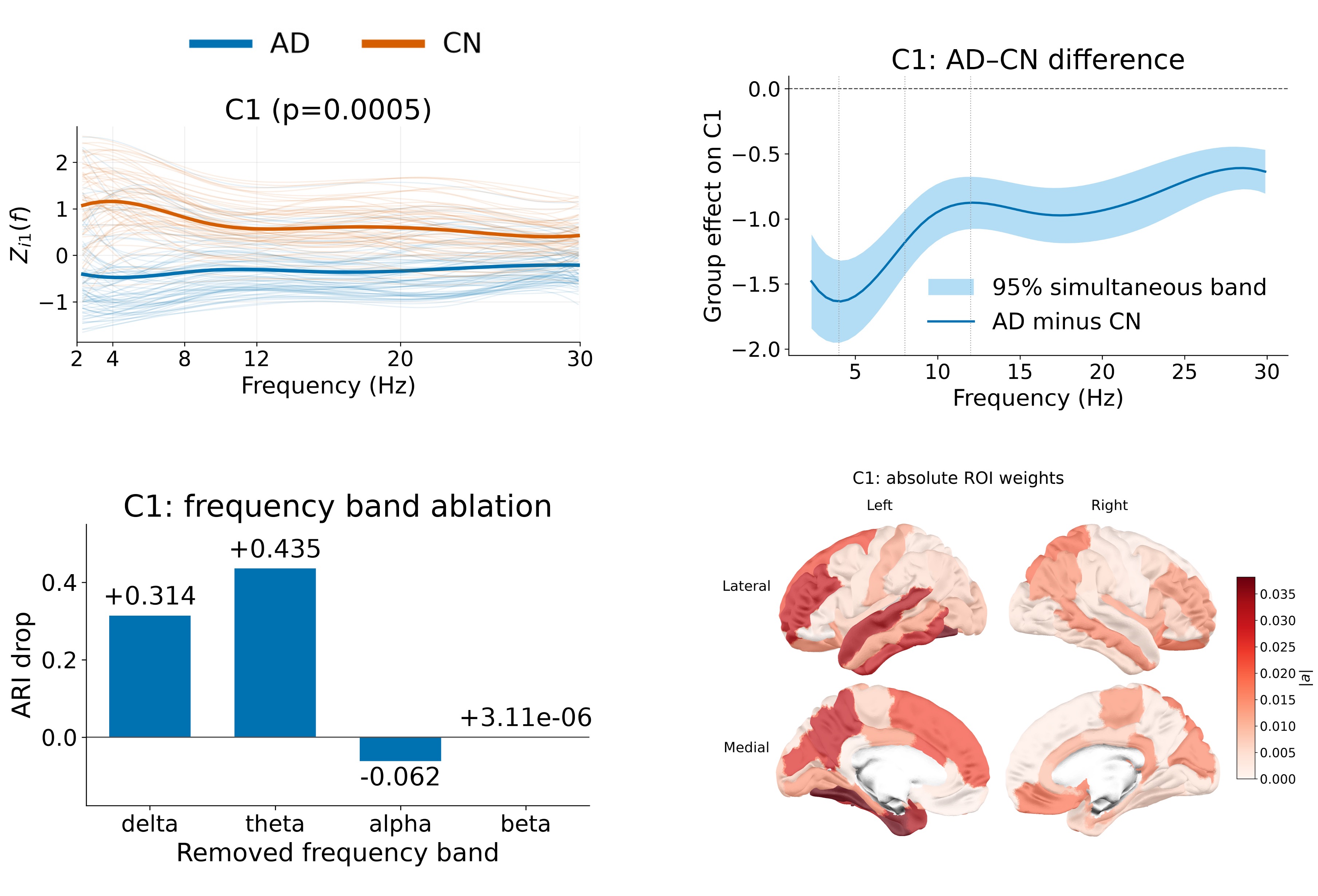}
    \caption{
   \textbf{Upper left:} The first DyMa-N component, $Z_{i1}(f)$, for the AD and CN groups. Thin lines represent individual curves, and thick lines represent group means.
    \textbf{Upper right:} The estimated AD--CN difference in the first component with a shaded 95\% exploratory confidence band.
    \textbf{Lower left:} Frequency-band ablation results, measured by the decrease in ARI after excluding each band and refitting DyMa-N. Positive values indicate poorer clustering performance.
    \textbf{Lower right:} Brain plot of the absolute regional weights, $|\widehat{a}_r|$, obtained from functional canonical correlation analysis between the regional PSD curves and the first component.
}
    \label{fig:ADC1}
\end{figure}

To understand what drives the strong clustering performance of DyMan-N, we examine the functional representations from DyMa-N. Figure~S2 in Section~H.2 of the Supplementary Material shows the six nontrivial components for both groups. For each component, we test the difference between the group mean curves using a global permutation test based on their integrated squared difference. The first three components show significant differences after Bonferroni correction across six tests at the nominal $5\%/6$ level. We further apply $K$-means separately to the standardized seven-dimensional B-spline coefficient vectors of each component. The first component yields an ARI of $0.454$, while the others have ARIs near zero. Thus, although several components differ in their group means, only the first provides the clear separation of AD and CN in clustering.

We examine the first component more closely by estimating the AD--CN difference between its group mean curves. A subject-level bootstrap with the fitted DyMa-N representation held fixed leads to a $95\%$ exploratory confidence band. In the upper panels of Figure~\ref{fig:ADC1}, this band stays below zero across the analyzed frequencies, indicating higher mean component values in CN than in AD. The largest differences occur in the delta and theta bands.

To assess how much each band contributes to clustering, we remove one band at a time and refit DyMa-N. The lower-left panel of Figure~\ref{fig:ADC1} shows that excluding the theta band has the largest effect: the ARI falls from $0.454$ to $0.018$. Excluding the delta band also weakens clustering, lowering the ARI by $0.314$ to $0.140$. In contrast, excluding the beta band has little effect, whereas excluding the alpha band modestly increases the ARI to $0.516$. These findings point to delta and theta frequencies as the main contributors to the group separation captured by the first component, consistent with previous reports of delta/theta abnormalities in AD \citep{babiloni2021measures}.

Finally, we use functional canonical correlation analysis to relate the PSD curves from 68 regions of interest to the first DyMa-N component, which yields a functional correlation of 0.285. The larger absolute regional weights occur in the bilateral temporal and frontal cortices, with additional contributions from posterior parietal regions (lower-right panel of Figure~\ref{fig:ADC1}). Although the overall lobar pattern is similar across hemispheres, the weights tend to be larger on the left. The regional pattern broadly resembles the AD-related glucose hypometabolism shown in Figure~2a of \citet{jagust2018imaging}. The stronger  weights in the left hemisphere suggest a greater contribution from that side to the first component, consistent with earlier EEG findings \citep{schreiter1993quantitative}.

\section{Discussion}\label{sc_dis}

We have developed a dynamic manifold learning framework for nonlinear dimension reduction of high-dimensional functional data. Its novel fractional Sobolev penalty promotes smooth functional representations and leads to a continuum operator with a discrete spectrum. In the numerical studies, accounting for changing neighborhood structure improved performance, particularly in clustering. The resting-state MEG analysis further showed how the functional representations can reveal frequency-dependent group differences and interpretable regional patterns.

There are several remaining questions. The theory assumes that individual trajectories follow a common deterministic deformation of a reference manifold, as specified in Assumption~\ref{ass_1}. Allowing stochastic evolution or different dynamics across individuals would extend the framework to a wider range of data. It would also be useful to quantify how errors in reconstructing the observed trajectories affect their low-dimensional representations.

Another future theoretical direction concerns the normalized formulation in~\eqref{def_geig}. Although it can be computed and performed well in our experiments, the present theory covers the unnormalized procedure. A continuum characterization and spectral convergence theory for the normalized formulation would need to account for the interaction between integrated degree weighting and temporal regularization, which is technically challenging. Such results could guide the choice between the two formulations when observations are unevenly distributed across the manifold.

\section*{Disclosure Statement}
ChatGPT 6 has been used to check mathematical details and polish text. The authors report that there are no competing interests to declare.

\linespread{1}\selectfont
\bibliography{Ref_DM}

@Article{Hubert1985,
  author  = {Hubert, Lawrence and Arabie, Phipps},
  title   = {Comparing partitions},
  journal = {Journal of Classification},
  year    = {1985},
  volume  = {2},
  number  = {1},
  pages   = {193--218},
}

@InProceedings{ZelnikManor2004,
  author    = {Zelnik-Manor, Lihi and Perona, Pietro},
  title     = {Self-tuning spectral clustering},
  booktitle = {Advances in Neural Information Processing Systems},
  editor    = {Saul, Lawrence K. and Weiss, Yair and Bottou, L{\'e}on},
  year      = {2004},
  volume    = {17},
  pages     = {1601--1608},
  publisher = {MIT Press},
  address   = {Cambridge, MA},
  url       = {https://proceedings.neurips.cc/paper/2004/hash/40173ea48d9567f1f393b20c855bb40b-Abstract.html},
}

@Article{LeCun1998,
  author  = {LeCun, Yann and Bottou, L{\'e}on and Bengio, Yoshua and Haffner, Patrick},
  title   = {Gradient-based learning applied to document recognition},
  journal = {Proceedings of the IEEE},
  year    = {1998},
  volume  = {86},
  number  = {11},
  pages   = {2278--2324},
}

@Article{Happ2018,
  author  = {Happ, Clara and Greven, Sonja},
  title   = {Multivariate functional principal component analysis for data observed on different (dimensional) domains},
  journal = {Journal of the American Statistical Association},
  year    = {2018},
  volume  = {113},
  number  = {522},
  pages   = {649--659},
}

@Misc{McInnes2018,
  author       = {McInnes, Leland and Healy, John and Melville, James},
  title        = {{UMAP}: Uniform manifold approximation and projection for dimension reduction},
  year         = {2018},
  howpublished = {arXiv preprint arXiv:1802.03426},
  url          = {https://arxiv.org/abs/1802.03426},
}

@Article{Belkin2003,
  author  = {Belkin, Mikhail and Niyogi, Partha},
  title   = {{Laplacian} eigenmaps for dimensionality reduction and data representation},
  journal = {Neural Computation},
  year    = {2003},
  volume  = {15},
  number  = {6},
  pages   = {1373--1396},
}

@Article{Calder2022,
  author  = {Calder, Jeff and Garc{\'i}a Trillos, Nicol{\'a}s},
  title   = {Improved spectral convergence rates for graph {Laplacians} on $\varepsilon$-graphs and $k$-{NN} graphs},
  journal = {Applied and Computational Harmonic Analysis},
  year    = {2022},
  volume  = {60},
  pages   = {123--175},
}

@Article{Hall2007,
  author  = {Hall, Peter and Horowitz, Joel L.},
  title   = {Methodology and convergence rates for functional linear regression},
  journal = {The Annals of Statistics},
  year    = {2007},
  volume  = {35},
  number  = {1},
  pages   = {70--91},
}

@Book{Hsing2015,
  author    = {Hsing, Tailen and Eubank, Randall},
  title     = {Theoretical foundations of functional data analysis, with an introduction to linear operators},
  year      = {2015},
  series    = {Wiley Series in Probability and Statistics},
  publisher = {John Wiley \& Sons},
  address   = {Chichester},
}

@Article{Fowlkes2004,
  author  = {Fowlkes, Charless and Belongie, Serge and Chung, Fan and Malik, Jitendra},
  title   = {Spectral grouping using the {Nystr{\"o}m} method},
  journal = {IEEE Transactions on Pattern Analysis and Machine Intelligence},
  year    = {2004},
  volume  = {26},
  number  = {2},
  pages   = {214--225},
}

@InProceedings{Ting2010,
  author    = {Ting, Daniel and Huang, Ling and Jordan, Michael I.},
  title     = {An analysis of the convergence of graph {Laplacians}},
  booktitle = {Proceedings of the 27th International Conference on Machine Learning},
  year      = {2010},
  pages     = {1079--1086},
  publisher = {Omnipress},
  url       = {https://icml.cc/Conferences/2010/papers/554.pdf},
}

@Article{VonLuxburg2007,
  author  = {von Luxburg, Ulrike},
  title   = {A tutorial on spectral clustering},
  journal = {Statistics and Computing},
  year    = {2007},
  volume  = {17},
  number  = {4},
  pages   = {395--416},
}

@Article{Lin2019,
  author  = {Lin, Zhenhua and Yao, Fang},
  title   = {Intrinsic {Riemannian} functional data analysis},
  journal = {The Annals of Statistics},
  year    = {2019},
  volume  = {47},
  number  = {6},
  pages   = {3533--3577},
}

@Article{Shao2022,
  author  = {Shao, Lingxuan and Lin, Zhenhua and Yao, Fang},
  title   = {Intrinsic {Riemannian} functional data analysis for sparse longitudinal observations},
  journal = {The Annals of Statistics},
  year    = {2022},
  volume  = {50},
  number  = {3},
  pages   = {1696--1721},
}

@Article{Dai2021,
  author  = {Dai, Xiongtao and Lin, Zhenhua and M{\"u}ller, Hans-Georg},
  title   = {Modeling sparse longitudinal data on {Riemannian} manifolds},
  journal = {Biometrics},
  year    = {2021},
  volume  = {77},
  number  = {4},
  pages   = {1328--1341},
}

@Article{Dai2018,
  author  = {Dai, Xiongtao and M{\"u}ller, Hans-Georg},
  title   = {Principal component analysis for functional data on {Riemannian} manifolds and spheres},
  journal = {The Annals of Statistics},
  year    = {2018},
  volume  = {46},
  number  = {6B},
  pages   = {3334--3361},
}

@Book{Banerjee2025,
  author    = {Banerjee, Sudipto and Gelfand, Alan E. and Carlin, Bradley P.},
  title     = {Hierarchical modeling and analysis for spatial data},
  year      = {2026},
  edition   = {3rd},
  publisher = {CRC Press},
  address   = {Boca Raton, FL},
}

@Article{Salvana2020,
  author  = {Salva{\~n}a, Mary Lai O. and Genton, Marc G.},
  title   = {Nonstationary cross-covariance functions for multivariate spatio-temporal random fields},
  journal = {Spatial Statistics},
  year    = {2020},
  volume  = {37},
  pages   = {100411},
}

@Article{Trillos2020,
  author  = {Garc{\'i}a Trillos, Nicol{\'a}s and Gerlach, Moritz and Hein, Matthias and Slep{\v{c}}ev, Dejan},
  title   = {Error estimates for spectral convergence of the graph {Laplacian} on random geometric graphs toward the {Laplace--Beltrami} operator},
  journal = {Foundations of Computational Mathematics},
  year    = {2020},
  volume  = {20},
  number  = {4},
  pages   = {827--887},
}

@Article{Hein2007,
  author  = {Hein, Matthias and Audibert, Jean-Yves and von Luxburg, Ulrike},
  title   = {Graph {Laplacians} and their convergence on random neighborhood graphs},
  journal = {Journal of Machine Learning Research},
  year    = {2007},
  volume  = {8},
  number  = {48},
  pages   = {1325--1368},
  url     = {https://www.jmlr.org/papers/v8/hein07a.html},
}

@Article{Belkin2008,
  author  = {Belkin, Mikhail and Niyogi, Partha},
  title   = {Towards a theoretical foundation for {Laplacian}-based manifold methods},
  journal = {Journal of Computer and System Sciences},
  year    = {2008},
  volume  = {74},
  number  = {8},
  pages   = {1289--1308},
}

@Book{Reed2012,
  author    = {Reed, Michael and Simon, Barry},
  title     = {Methods of modern mathematical physics: Functional analysis},
  year      = {1980},
  volume    = {1},
  edition   = {Revised and enlarged},
  publisher = {Academic Press},
  address   = {San Diego, CA},
  isbn      = {9780125850506},
}

@Book{Ramsay2005,
  author    = {Ramsay, James O. and Silverman, Bernard W.},
  title     = {Functional data analysis},
  year      = {2005},
  edition   = {2nd},
  series    = {Springer Series in Statistics},
  publisher = {Springer},
  address   = {New York},
}

@Article{Yao2024,
  author  = {Yao, Zhigang and Su, Jiaji and Yau, Shing-Tung},
  title   = {Manifold fitting with {CycleGAN}},
  journal = {Proceedings of the National Academy of Sciences of the United States of America},
  year    = {2024},
  volume  = {121},
  number  = {5},
  pages   = {e2311436121},
}

@Article{Tenenbaum2000,
  author  = {Tenenbaum, Joshua B. and de Silva, Vin and Langford, John C.},
  title   = {A global geometric framework for nonlinear dimensionality reduction},
  journal = {Science},
  year    = {2000},
  volume  = {290},
  number  = {5500},
  pages   = {2319--2323},
}

@Article{Chen2012,
  author  = {Chen, Dong and M{\"u}ller, Hans-Georg},
  title   = {Nonlinear manifold representations for functional data},
  journal = {The Annals of Statistics},
  year    = {2012},
  volume  = {40},
  number  = {1},
  pages   = {1--29},
}

@Article{Lin2021,
  author  = {Lin, Zhenhua and Yao, Fang},
  title   = {Functional regression on the manifold with contamination},
  journal = {Biometrika},
  year    = {2021},
  volume  = {108},
  number  = {1},
  pages   = {167--181},
}

@Article{Tan2024,
  author  = {Tan, Ruoxu and Zang, Yiming and Yin, Guosheng},
  title   = {Nonlinear dimension reduction for functional data with application to clustering},
  journal = {Statistica Sinica},
  year    = {2024},
  volume  = {34},
  number  = {3},
  pages   = {1391--1412},
}

@Article{Tan2026,
  author  = {Tan, Ruoxu and Zang, Yiming},
  title   = {Supervised manifold learning for functional data},
  journal = {Journal of Computational and Graphical Statistics},
  year    = {2026},
  volume  = {35},
  number  = {2},
  pages   = {951--962},
}

@InProceedings{Lipman2022,
  author    = {Lipman, Yaron and Chen, Ricky T. Q. and Ben-Hamu, Heli and Nickel, Maximilian and Le, Matthew},
  title     = {Flow matching for generative modeling},
  booktitle = {The Eleventh International Conference on Learning Representations},
  year      = {2023},
  url       = {https://openreview.net/forum?id=PqvMRDCJT9t},
}

@Misc{Tan2026a,
  author       = {Tan, Ruoxu and Jian, Mingjie and Zang, Yiming},
  title        = {Semi-supervised classification for noisy functional data with application to astronomical spectra},
  year         = {2026},
  howpublished = {arXiv preprint arXiv:2603.29215},
  url          = {https://arxiv.org/abs/2603.29215},
}

@Book{Fan1996,
  author    = {Fan, Jianqing and Gijbels, Irene},
  title     = {Local polynomial modelling and its applications},
  year      = {1996},
  series    = {Monographs on Statistics and Applied Probability},
  volume    = {66},
  publisher = {Chapman \& Hall},
  address   = {London},
}

@Article{Hu2024,
  author  = {Hu, Xiaoyu and Yao, Fang},
  title   = {Dynamic principal component analysis in high dimensions},
  journal = {Journal of the American Statistical Association},
  year    = {2024},
  volume  = {119},
  number  = {545},
  pages   = {308--319},
}

@Article{Shao2025,
  author  = {Shao, Lingxuan and Yao, Fang},
  title   = {Dynamic principal component analysis from a global perspective},
  journal = {Bernoulli},
  year    = {2025},
  volume  = {31},
  number  = {1},
  pages   = {649--670},
}

@Article{Ouyang2025,
  author  = {Ouyang, Wenbo and Wu, Ruiyang and Hao, Ning and Zhang, Hao Helen},
  title   = {Dynamic supervised principal component analysis for classification},
  journal = {Journal of Computational and Graphical Statistics},
  year    = {2025},
  volume  = {34},
  number  = {4},
  pages   = {1446--1455},
}

@Article{Xue2024,
  author  = {Xue, Kaijie and Yang, Jin and Yao, Fang},
  title   = {Optimal linear discriminant analysis for high-dimensional functional data},
  journal = {Journal of the American Statistical Association},
  year    = {2024},
  volume  = {119},
  number  = {546},
  pages   = {1055--1064},
}

@Article{Guo2025,
  author  = {Guo, Shaojun and Li, Dong and Qiao, Xinghao and Wang, Yizhu},
  title   = {From sparse to dense functional data in high dimensions: Revisiting phase transitions from a non-asymptotic perspective},
  journal = {Journal of Machine Learning Research},
  year    = {2025},
  volume  = {26},
  number  = {15},
  pages   = {1--40},
  url     = {https://www.jmlr.org/papers/v26/23-1578.html},
}

@Article{Wang2016,
  author  = {Wang, Jane-Ling and Chiou, Jeng-Min and M{\"u}ller, Hans-Georg},
  title   = {Functional data analysis},
  journal = {Annual Review of Statistics and Its Application},
  year    = {2016},
  volume  = {3},
  number  = {1},
  pages   = {257--295},
}

@Book{DeBoor1978,
  author    = {de Boor, Carl},
  title     = {A practical guide to splines},
  year      = {1978},
  series    = {Applied Mathematical Sciences},
  volume    = {27},
  publisher = {Springer-Verlag},
  address   = {New York},
}

@article{babiloni2021measures,
  title={Measures of resting state {EEG} rhythms for clinical trials in {Alzheimer's} disease: Recommendations of an expert panel},
  author={Babiloni, Claudio and Arakaki, Xianghong and Azami, Hamed and Bennys, Karim and Blinowska, Katarzyna and Bonanni, Laura and Bujan, Ana and Carrillo, Maria C and Cichocki, Andrzej and de Frutos-Lucas, Jaisalmer and others},
  journal={Alzheimer's \& Dementia},
  volume={17},
  number={9},
  pages={1528--1553},
  year={2021},
}

@article{jagust2018imaging,
  title={Imaging the evolution and pathophysiology of {Alzheimer} disease},
  author={Jagust, William},
  journal={Nature Reviews Neuroscience},
  volume={19},
  number={11},
  pages={687--700},
  year={2018},
}

@article{schreiter1993quantitative,
  title={Quantitative {EEG} analysis in early onset {Alzheimer's} disease: A controlled study},
  author={Schreiter-Gasser, Ursula and Gasser, Theo and Ziegler, Peter},
  journal={Electroencephalography and Clinical Neurophysiology},
  volume={86},
  number={1},
  pages={15--22},
  year={1993},
}

@article {kudo2024neuro,
article_type = {journal},
title = {Neurophysiological trajectories in {Alzheimer's} disease progression},
author = {Kudo, Kiwamu and Ranasinghe, Kamalini G and Morise, Hirofumi and Syed, Faatimah and Sekihara, Kensuke and Rankin, Katherine P and Miller, Bruce L and Kramer, Joel H and Rabinovici, Gil D and Vossel, Keith and Kirsch, Heidi E and Nagarajan, Srikantan S},
editor = {Herrmann, Björn and Behrens, Timothy E},
volume = 12,
year = 2024,
month = {mar},
pub_date = {2024-03-28},
pages = {RP91044},
citation = {eLife 2024;12:RP91044},
journal = {eLife},
issn = {2050-084X},
publisher = {eLife Sciences Publications, Ltd},
}

@article{hornero2008spectral,
  title={Spectral and nonlinear analyses of {MEG} background activity in patients with {Alzheimer's} disease},
  author={Hornero, Roberto and Escudero, Javier and Fern{\'a}ndez, Alberto and Poza, Jes{\'u}s and G{\'o}mez, Carlos},
  journal={IEEE Transactions on Biomedical Engineering},
  volume={55},
  number={6},
  pages={1658--1665},
  year={2008},
}

@article{huang2024connectivity,
  title={Connectivity analyses for task-based {fMRI}},
  author={Huang, Shenyang and De Brigard, Felipe and Cabeza, Roberto and Davis, Simon W},
  journal={Physics of Life Reviews},
  volume={49},
  pages={139--156},
  year={2024},
}

\end{document}